\documentclass[12pt]{article}
\usepackage{amsmath,amssymb,amsthm}
\usepackage{mathrsfs}
\usepackage{booktabs}
\usepackage{multirow}
\usepackage[table]{xcolor}
\usepackage{float}
\usepackage{caption}
\usepackage{graphicx}
\usepackage{natbib}
\usepackage{hyperref}
\usepackage[margin=1.25in]{geometry}
\usepackage{setspace}
\newtheorem{theorem}{Theorem}
\newtheorem{proposition}{Proposition}
\newtheorem{lemma}{Lemma}

\newtheorem{assumption}{Assumption}
\newtheorem{definition}{Definition}
\theoremstyle{definition}
\newtheorem{remark}{Remark}
\newtheorem{example}{Example}

\title{Classification in Equilibrium:\\ Structure of Optimal Decision Rules\thanks{We acknowledge the financial support of the Russell Sage Foundation, and the comments of Avi Acharya, Steve Callander, Tom Clark, Bailey Flanigan, Moritz Hardt, Navin Kartik, Ben Klemens, Neil Malhotra, Juan Perdomo, Chara Podimata, Ken Shotts, and audience members at the Carnegie Mellon Department of Philosophy, Rutgers EconCS Seminar, Stanford Graduate School of Business, Vanderbilt Department of Economics, Florida State Department of Economics, Purdue Department of Economics, University of Utah Eccles School of Business, and Columbia University Political Economy Seminar.  During the preparation of this work, Claude was used to check grammar and verify derivations. Both authors reviewed and edited the output as needed and take full responsibility for the content of the published article. This paper subsumes and supersedes the earlier working paper \textit{Optimal Classification with Endogenous Behavior} (Penn 2025; arXiv:2504.06127).  Readers should cite the present paper in its place. 
}}

\author{Elizabeth Maggie Penn\footnote{Professor of Political Science and Data \& Decision Sciences, Emory University. Email: \textit{elizabeth.m.penn@gmail.com}} \and John W. Patty\footnote{Professor of Political Science and Data \& Decision Sciences, Emory University. Email: \textit{jwpatty@gmail.com}}}

\date{\today}

\begin{document}

\maketitle

\begin{abstract}
We characterize optimal binary classification when the individuals being classified respond to the rule. A designer commits to a classification rule based on a noisy behavior-dependent signal, after which an individual privately observes his or her cost of compliance and chooses a behavior optimized for the designer's rule. We show that a simple optimum always exists: whatever the designer's linear objective---accurate classification, maximal compliance, the exploitation of noncompliers, or anything else---some optimal rule is deterministic and partitions the signal space into no more intervals than the number of behaviors available to the individual. In the canonical two-behavior case, a binding capacity (quota) constraint raises this bound by at most one additional cut. We then show that such optima can appear pathological: a designer who seeks only accurate classification may optimally reward the \textit{lowest} signals, depressing compliance in order to reshape the base rate it must classify in equilibrium. We trace this to adverse selection rather than to the problem's more familiar moral-hazard features---when the individual's cost of compliance is instead commonly known, every compliance-oriented designer's optimal rule is an ordinary right-tailed threshold.
\end{abstract}

\newpage

\section{Introduction}

Classification is ubiquitous in economic, political, and social settings.  Employers establish hiring and promotion standards, regulators use criteria to determine what products may be sold, and individuals are constantly classifying each other in seemingly countless ways. Indeed, many seemingly unrelated situations, such as bargaining, contracting, principal-agent dynamics, and voting aggregation, can be accurately described as classification problems. Following the rational expectations revolution and the advent of the economics of information \citep{Becker68, Spence73, Lucas76}, it is now widely accepted that individuals strategically react to the criteria used to evaluate them \citep{CourtyMarschke04}.  

When agents' choices respond to the decision rule used to predict or detect the decisions they make, the effects of any given decision rule depend on how the rule's own accuracy shapes the statistical properties of the data it ultimately must screen.  In other words, the data that one classifies is often itself a function of the details of the classifier itself.  In order to properly account for these effects, the designer must evaluate a proposed classifier's statistical performance (\textit{e.g.}, its accuracy) based on the data distribution it will actually induce and classify \textit{in equilibrium}.

In this article, we formalize this as a Stackelberg game.\footnote{This timing is standard in the strategic-classification literature (\textit{e.g.}, \citet{HardtEtAl16}).} The designer commits to a binary classification rule $\delta:\mathbf{R}\to[0,1]$ mapping each possible \textit{signal}, $s_i \in \mathbf{R}$, into the probability of a positive outcome, $d_i =1$. An individual, privately informed of his cost of compliance and the designer's chosen rule $\delta$, then chooses a \textit{behavior}, $\beta_i \in \mathcal{B}$, where $\mathcal{B}=\{0,1, \ldots, N-1\}$ for finite $N \geq 2$.  This behavior determines the distribution of the individual's \textit{signal}, $s_i \in \mathbf{R}$, the realization of which is then classified by the rule $\delta$.  We assume that the designer has linear (but otherwise arbitrary) preferences over $\mathcal{B} \times \{0,1\}$.

The individual's preferences are additively separable in two things: the behavior he or she chooses and the classification the rule then assigns. Throughout, the individual strictly prefers being rewarded to being punished, holding his or her behavior fixed. In the binary case this means a noncomplier prefers a \textit{false positive} (a reward despite not complying) to a correct negative, and a complier prefers a correct positive to a \textit{false negative} (a punishment despite complying). Behaviors differ in how costly they are to the individual, and these costs are his or her private information; it is the interplay between the reward a behavior is likely to earn and the cost it carries that the designer's rule ultimately shapes. We make these preferences, and the role of private costs, precise in Section~\ref{Sec:Model}.

Our analysis identifies the designer's \textit{globally optimal} rules.\footnote{By definition, the designer is indifferent between all optimal rules.}  Furthermore, for any linear payoff function for the designer, we characterize both the \emph{complexity} and the \emph{orientation} of at least one optimal rule. Specifically, our main result (Theorem~\ref{Nbound}) states that at least one optimal rule is deterministic, and partitions the set of signals that the individual's behavior might generate into no more than $N$ regions (\textit{i.e.}, it is an \textit{$(N-1)$-cut rule}).  In the classical binary classification setting (\textit{i.e.}, when $N=2$), this implies that there is always some optimal rule that is either constant (rewarding every signal or punishing every signal) or applies a single threshold (\textit{i.e.}, one-cut) to determine which signals to reward.  We also prove (and provide an example demonstrating) that---even if the designer seeks to maximize the accuracy of the rule's classifications in equilibrium---the optimal rule might be a \textit{left-tailed threshold rule}, rewarding individuals for lower signals and punishing individuals for higher signals.\footnote{We also discuss why this is \textit{not} a contradiction of the Neyman-Pearson lemma.}  We also leverage the classic binary classification setting to demonstrate that, \textit{for an accuracy-maximizing designer}, a left-tailed threshold rule is optimal \textit{only} because of the adverse selection aspect of the designer's problem: the hidden nature of the individual's intrinsic cost of compliance.  In the same setting, we also prove that, if the designer is subject to an exogenous \textit{quota} constraint, restricting the \textit{ex ante} probability that the individual may be rewarded, then an optimal rule might require more than one cut, but never more than two (Proposition~\ref{Pr:BinaryQuota}).  We conclude by providing two examples of optimal two-cut rules and interpret these two variants (\textit{inner two-cut} and \textit{outer two-cut} rules) in the context of ``gaming'' or cheating by an individual who has three behaviors to choose from when confronted by a test with only two possible outcomes.  

\subsection{Related literature} 

Before discussing other scholars' related work, we note that this article subsumes and generalizes \citet{Penn25Endog}, which studies binary classification of an individual whose behavior is endogenous to the classifier and shows that the most accurate rule is either a right- or a left-tailed threshold.\footnote{\cite{Penn25Endog} refers to such rules as ``negative threshold rules.'' We have changed the terminology, which some readers found confusing.}  This article extends that work in several ways. First, our main result (Theorem~\ref{Nbound}) bounds the complexity of the designer' optimal rule, for any linear payoff function for the designer, and for any finite number of behaviors the individual might have to choose from: there is always an optimal rule that requires no more than $N-1$ cuts.  Additionally, we show that, when the individual has exactly two behaviors to choose from, and the designer faces a quota constraint (limiting the overall probability that the individual may be rewarded), the designer always has an optimal rule that requires no more than 2 cuts (Proposition~\ref{Pr:BinaryQuota}).  Finally, we argue that the optimality of left-tailed rules is a consequence of the designer's implicit \emph{adverse selection} problem (Proposition~\ref{prop:obs}).  

Our model lies at the intersection of at least four distinct and active literatures. \\~\\
\noindent \textsc{Behavioral responsiveness.} A central premise of our model is that individuals respond to how they believe their choices will be classified in the future.  This implies that the data the classifier must classify in equilibrium will be a function of the rule used to classify it.\footnote{A classic presentation of such a phenomenon is offered by \cite{Goodhart84}.} This is a broadly acknowledged challenge, spanning literatures such as statistical discrimination,\footnote{For example, see \citep{CoateLoury93,Phelps72,Arrow73Discrimination,RothschildStiglitz76}} strategic classification,\footnote{See \citep{HardtEtAl16,HuEtAl19,MilliEtAl19,JungEtAl20,Podimata25}.} and performative prediction.\footnote{For example, \citep{PerdomoZrnicMendlerDunnerHardt2020,KimPerdomo23}. This phenomenon is increasingly termed \emph{performativity} in the machine-learning literature; we retain the more neutral ``behavioral responsiveness'' because our emphasis is on the micro-foundations of the response rather than on treating it as an exogenous map.} One distinction within these literatures is how the behavioral responsiveness is modeled.  Social scientific and game theoretic models---the tradition within which we work in this article---tend to provide explicit micro-foundations (\textit{i.e.}, preferences for the to-be-classified individual) for the rule's behavioral response, while statistical models tend to represent the response as an exogenous function.  The social scientific approach has the cost of requiring extra machinery, and the advantage of allowing one to more directly reach conclusions about individual and collective welfare.\\~\\
\noindent \textsc{Contracting and coarse instruments.} The classic contracting literature\footnote{For example, \cite{Mirrlees76,Holmstrom79,GrossmanHart83}.} assumes that the principal can reward the agent using a continuous reward.  Our model's designer instead has access only to a binary, ``reward or not'' decision over which to contract with the individual.  In addition to reflecting the reality in many institutional settings (\textit{e.g.}, hiring, certification, and regulatory approval), this restriction ensures that the agent's moral-hazard problem is costly in equilibrium to both the designer and the individual.\footnote{Among others, see \cite{Picard87,MelumadReichelstein89,CaillaudGuesnerieRey92}.} A recent contribution closely related to ours is offered by \citet{GottliebMoreira22}: the conditions that they show sufficient to ensure the optimality of simple contracts are essentially equivalent to the conditions that we show ensure the optimality of a single-threshold rule when the individual has only two behaviors to choose from (Theorem~\ref{quotaTheorem}).\\~\\
\noindent \textsc{Testing under commitment.} Our framework connects with the economic literature on how to design tests in anticipation of how individuals will strategically respond to the test itself.  For example, the fact that the designer might find a left-tailed threshold optimal (Theorem~\ref{quotaTheorem} and Example~\ref{Ex:LeftTailedOptimalAccuracy}) is comparable to recent work demonstrating the potential value of committing to a less sensitive test.\footnote{For example, see \cite{FrankelKartikMuddled,FrankelKartik22,Ball25}.} More generally, our main result (Theorem~\ref{Nbound}) is related to recent work on optimal tests in the presence of ``gaming'' by the tested individual.\footnote{Among others, see \citet{Zapechelnyuk20} and \citet{PerezRichetSkreta22}.}  Our assumption that the designer possesses the ability to commit to the rule before the individual chooses his or her behavior allows us to derive the designer's \textit{globally optimal rule}.\\~\\
\noindent \textsc{Statistical decision theory and applications.} Our model is deliberately abstract.  In the baseline case in which the individual has only two behaviors to choose from, this allows us to both derive new results and re-derive some canonical results.\footnote{Among many others, see \cite{Savage54,KarlinRubin56,Berger85}.}  Because we allow the designer to hold any linear preferences over the (generalized) confusion matrix,\footnote{For example, see \citep{BarocasHardtNarayanan23}.} our model is consistent with many applied models, including electoral accountability,\footnote{For example, \cite{Barro73,Ferejohn86}.} educational standards,\footnote{For example, \cite{Costrell94,Betts98}.} up-or-out promotion,\footnote{See \cite{KahnHuberman88}.} legal standards of proof,\footnote{Among others, see \cite{Becker68,RubinfeldSappington87}.} as well as the emerging literature on algorithmic fairness in economics, political science, and public policy.\footnote{For example, see \cite{PennPatty25AlgEndog}.}

\paragraph{Structure of the article.} Section~\ref{Sec:Model} presents our model. Section~\ref{Sec:Threshold} analyzes the binary case, $\mathcal{B}=\{0,1\}$: some optimal rule is a single threshold, which may be right- or left-tailed depending on the designer's payoffs; a left-tailed rule is optimal only when the individual's cost of compliance is private, \textit{i.e.}, under adverse selection; and a binding quota can make a second cut necessary. Section~\ref{Sec:GeneralModel} turns to general $N$ and establishes the paper's main result: some optimal rule has at most $N-1$ cuts. Section~\ref{Sec:Examples} illustrates the case of $N=3$ with two examples in which the designer wants to maximize accuracy and the individual can ``cheat''---one with an outer two-cut optimum, one with an inner two-cut optimum. Section~\ref{Sec:Conclusion} concludes.
\section{The Model \label{Sec:Model}}

Our model involves two players, an individual, $i$, and a designer, $D$.  The individual must choose a \textbf{behavior}, $\beta_i \in \mathcal{B}$, where $\mathcal{B}=\{0,1,\ldots, N-1\}$, where $N\geq 2$.  Prior to choosing his or her behavior, $i$ observes his or her \textbf{cost of compliance}, which we denote by $c_i \in \mathbf{R}$.  This cost is privately observed by $i$, but it is common knowledge that $c_i$ is drawn according to a differentiable distribution possessing full support on $\mathbf{R}$.  We denote the cumulative distribution function (CDF) and probability density function (PDF) of this distribution by $F$ and $f$, respectively.  Because this distribution has full support on $\mathbf{R}$, the compliance cost $c_i$ may be negative: a negative $c_i$ describes an individual who finds complying intrinsically attractive---one who would comply even absent any reward---rather than one who must be induced to comply solely by the prospect of a reward. Whether such intrinsic motivation helps or hurts the designer depends on her payoffs, which we leave arbitrary.  The cost of choosing any given behavior $\beta_i \in \mathcal{B}$ is directly determined by $c_i$.  Specifically, if $i$ chooses behavior $\beta_i \in \mathcal{B}$, then $i$ incurs a direct compliance cost equal to $\kappa_{\beta_i} \cdot c_i$, where $\kappa_{\beta_i} \geq 0$ for each $\beta_i \in \mathcal{B}$.  We assume these marginal costs are \emph{pairwise distinct}: $\kappa_\beta \neq \kappa_{\beta'}$ for all $\beta \neq \beta' \in \mathcal{B}$, and we adopt the normalizations $\kappa_0=0$ and $\kappa_1=1$, which fix the origin and scale of the cost (without loss of generality, since the scale of $(\kappa,c_i)$ is absorbed into the free distribution $F$); the remaining marginal costs range freely over $\mathbf{R}_+$, so a behavior can be more costly ($\kappa_\beta>1$) or less costly ($\kappa_\beta\in(0,1)$) to the individual than baseline compliance:\footnote{The assumption that $\beta\neq \hat{\beta}$ implies $\kappa_\beta \neq \kappa_{\hat{\beta}}$ is analytically convenient (and, obviously, the generic case in $\mathbf{R}_+^N$).  That said, it \textit{is} arguably strategically relevant in a more general setting, such as if the individual has the ability to manipulate his or her own $\kappa$ values.  We leave such an extension for future work.}
\begin{eqnarray*}
\kappa_0 & = & 0, \text{ and} \\
\kappa_1 & = & 1.
\end{eqnarray*}

\paragraph{Behaviors and Signals.} After choosing $\beta_i \in \mathcal{B}$, individual $i$ generates a behavior-conditional \textbf{signal}, $s_i \in \mathbf{R}$.  We assume that the conditional distribution of $s_i$ is differentiable and possesses full support on $\mathbf{R}$. We denote the CDF and PDF of this distribution by $G_{\beta_i}$ and $g_{\beta_i}$, respectively, and for notational simplicity, we denote the profile of CDFs and PDFs by $G=(G_0, G_1, \ldots, G_{N-1})$ and $g=(g_0,g_1,\ldots, g_{N-1})$, respectively.  

For analytical tractability, we assume that the $N$ signal densities $\{g_\beta\}_{\beta\in\mathcal{B}}$ form a \textit{Chebyshev system}.
\begin{assumption}\label{NbehaviorAss}
Every linear combination $\sum_{\beta\in\mathcal{B}} C_\beta\, g_\beta$ whose coefficients are not all zero has at most $N-1$ zeros on $\mathbf{R}$.
\end{assumption}
The strength of Assumption~\ref{NbehaviorAss} depends sharply on the number of behaviors. When there are two behaviors ($N=2$), it is \emph{equivalent to the strict monotone likelihood ratio property} (MLRP): the single combination $C_0 g_0+C_1 g_1$ has at most one zero precisely when the likelihood ratio $g_1/g_0$ is strictly monotone. This is a standard and relatively mild restriction. We adopt the convention---without loss of generality---that the signal is oriented so that $g_1/g_0$ is strictly \emph{increasing} in $s$, and we refer to this convention as our \textbf{orientation normalization}. It is only a labeling choice: if the ratio were decreasing, reflecting the signal axis, $s\mapsto -s$, makes it increasing while preserving differentiability and full support, and merely exchanges the ``right-tailed'' and ``left-tailed'' labels defined below.\footnote{We fix this orientation only so that our statements align with the usual convention in binary classification that higher signals are more indicative of compliance; none of our two-behavior results depend on it.}

For three or more behaviors ($N\ge 3$), Assumption~\ref{NbehaviorAss} is considerably stronger. It is a \emph{joint} restriction on the whole collection $\{g_\beta\}$---that they form a Chebyshev system---rather than a family of pairwise comparisons, and, unlike the $N=2$ case, it cannot be arranged by relabeling the signal: pairwise MLRP among the densities does not imply it. It is nonetheless satisfied in each of the following commonly used families:
\begin{itemize}
\item $(g_\beta)_{\beta\in\mathcal{B}}$ belong to a common exponential family, $g_\beta(s)=h(s)\,e^{a_\beta+b_\beta\phi(s)}$, with $\phi$ strictly monotone and the $b_\beta$ distinct; and
\item $(g_\beta)_{\beta\in\mathcal{B}}$ form a translation family, $g_\beta(s)=p(s-\mu_\beta)$ with distinct $\mu_\beta$, whose kernel $p$ is strictly totally positive of order $N$---as for the Normal, Logistic, and Gumbel families \citep{Schoenberg51,Karlin68}.
\end{itemize}

\paragraph{Decisions.} After observing $s_i$, the designer makes a binary decision for $i$, denoted by $d_i\in\{0, 1\}$, where $d_i=1$ denotes $i$ being \textit{rewarded} and $d_i=0$ denotes $i$ being \textit{punished}.  

\paragraph{The Individual's Payoff.} We represent $i$'s payoff from $(\beta_i,d_i)$ as follows:
\begin{equation}
    \label{Eq:IndividualPayoff}
    u_i(\beta_i,d_i; r, c_i) = r \cdot d_i - c_i \cdot \kappa_{\beta_i},
\end{equation}
where $r>0$ is an exogenous and commonly known parameter.\footnote{If $r=0$, then individual $i$'s optimal choice of $\beta_i$ is independent of the classifier $\delta$.}\footnote{Holding behavior fixed, the individual always prefers $d_i=1$ to $d_i=0$, since $r>0$. Across behaviors the comparison is more subtle: in the binary case the individual prefers a false positive (noncompliance rewarded) to a false negative (compliance punished) precisely when $r+c_i>0$, \textit{i.e.}, when the compliance cost satisfies $c_i>-r$.} 
 
\paragraph{The Designer's Payoff.} We represent $D$'s payoff from $(\beta_i,d_i)$ as follows:
\[
u_D(\beta_i,d_i) = A_{\beta_i}^{d_i},
\]
where, for each $\beta \in \mathcal{B}$ and $d\in \{0,1\}$, $A_\beta^d \in \mathbf{R}$ is exogenous and common knowledge.  

\paragraph{Environments.}  We refer to any tuple $\mathcal{E}=(r,\kappa,F,G,u_D)$ satisfying the assumptions above as an \textbf{environment}, and we write $\mathscr{E}$ for the set of all such environments.\footnote{We endow $\mathscr{E}$ with the product of the Euclidean topology on the finite dimensional component and the topology of uniform convergence on the infinite-dimensional component, under which $\mathscr{E}$ is a metric space. Concretely, two environments are close when their finite-dimensional parameters $(r,\kappa,u_D)$ are close in the Euclidean sense and their cost and signal distribution functions $(F,G)$ are uniformly close, in the sup norm; the results that hold ``on an open set of environments'' (the second conclusion of Theorem~\ref{quotaTheorem} and Proposition~\ref{Pr:BinaryQuota}) are in this sense robustness statements, continuing to hold under every sufficiently small perturbation of the payoffs, costs, and signal distributions.} 

\subsection{Rules}

A rule for the designer, $\delta$, is any mapping from the space of signals, $\mathbf{R}$, into a probability of classifying $i$ as $d_i=1$:
\[
\delta(s): \mathbf{R} \to [0,1],
\]
where $\delta(s) \equiv \Pr[d_i=1; s_i=s, \delta]$.  We restrict the designer to choosing a measurable rule $\delta$ (so $\mathcal{D}$ is the set of measurable $\delta:\mathbf{R}\to[0,1]$), and endow $\mathcal{D}$ with the weak$^\ast$ topology.  For any environment $\mathcal{E}$ and behavior $\beta \in \mathcal{B}$, a rule $\delta$'s $\mathbf{\beta}$\textbf{-success probability} is defined as follows:
\[
S_\beta(\delta;\mathcal{E}) \equiv \Pr\left[d_i=1; \beta_i=\beta, \delta, \mathcal{E}\right].
\]
In other words, $S_\beta(\delta;\mathcal{E})$ represents the probability that $i$ is classified as $d_i=1$ under $\delta$ if $i$ chooses $\beta_i=\beta$ in environment $\mathcal{E}$.  We now characterize a parameterized set of families of rules, which we refer to as $K$-cut rules.

\paragraph{$K$-Cut Rules.} For any nonnegative integer $K \geq 0$, a rule $\delta \in \mathcal{D}$ is a \textbf{$K$-cut rule} if there exist $K$ cutpoints $\tau_1<\tau_2<\cdots<\tau_K$ in $\mathbf{R}$ such that, on the $K+1$ intervals $I_0=(-\infty,\tau_1)$, $I_1=(\tau_1,\tau_2)$, $\ldots$, $I_K=(\tau_K,+\infty)$ that they induce, $\delta$ is:\footnote{When $K=0$, there are no cutpoints, and $I_0=\mathbf{R}$.}
\begin{enumerate}
\item almost everywhere $\{0,1\}$-valued, 
\item almost everywhere constant on each interval, and 
\item different-valued on adjacent intervals: $\delta|_{I_{j-1}}\neq\delta|_{I_j}, \, \forall \, j=1,\ldots,K$.
\end{enumerate}
We denote the family of rules with \textit{at most} $K$ cuts (\textit{i.e.} $j$-cut rules for some $j\leq K$) by $\mathcal{T}^K$.\footnote{Note that $\mathcal{T}^{K-1} \subset \mathcal{T}^K$ for any $K\geq 1$.  Our results establish the maximal value $K$ that might be required for an optimal rule, so this nesting is unimportant for our purposes.}  As we return to below, the set $\mathcal{T}^1$ represents the familiar set of \textit{threshold functions}.  We now restate the timing of the decisions in our model.

\subsection{Timing of the Game} 

We analyze the model as a Stackelberg game: the designer $D$ commits to a rule, $\delta$, before $i$ chooses behavior, as follows:
\begin{enumerate}
\item The environment $\mathscr{E}$ is made common knowledge to $D$ and $i$.
\item The designer $D$ publicly commits to a rule $\delta$.
\item Individual $i$ privately observes cost $c_i$, drawn according to $F$.
\item Individual $i$ chooses behavior $\beta_i\in \mathcal{B}$.
\item Signal $s_i$ is generated according to $G_{\beta_i}$.
\item Individual $i$ is rewarded or punished according to $\delta(s_i)$.
\item Individual $i$ and $D$ receive payoffs, $u_i(\beta_i,d_i)$ and $u_D(\beta_i,d_i)$.
\end{enumerate}

\subsection{Optimal Classification Rules} 

For any environment $\mathcal{E}$, classification rule $\delta \in \mathcal{D}$, and behavior $\beta \in \mathcal{B}$, we denote the likelihood $i$ chooses behavior $\beta$ by $\pi_\beta^*(\delta; \mathcal{E})$, and the designer's \textit{ex ante} equilibrium expected payoff from $\delta$ in $\mathcal{E}$ by:\footnote{For simplicity, when there is no risk of confusion, we simply write $\pi_\beta^*(\delta)\equiv \pi_\beta^*(\delta; \mathcal{E})$ and $U_D(\delta; \mathcal{E}) \equiv U_D(\delta)$.}
\begin{equation}
\label{dUtility}
U_D(\delta; \mathcal{E}) = \sum_{\beta \in \mathcal{B}} \pi_\beta^*(\delta; \mathcal{E}) \cdot \left(S_\beta(\delta; \mathcal{E}) \cdot A_\beta^1 + \left(1-S_\beta(\delta; \mathcal{E})\right) \cdot A_\beta^0\right).
\end{equation}
With these in hand, we refer to a classification rule $\delta \in \mathcal{D}$ as \textit{optimal} if no other rule yields the designer a strictly greater expected payoff.
\begin{definition}
For any environment $\mathcal{E}$, a rule $\delta \in \mathcal{D}$ is \textbf{optimal} given $\mathcal{E}$ if 
\[
\delta' \in \mathcal{D} \Rightarrow U_D(\delta; \mathcal{E}) \geq U_D(\delta'; \mathcal{E}).
\]
\end{definition}
\noindent We denote the set of classification rules that are optimal given $\mathcal{E}$ by $O(\mathcal{E})$.  

\begin{remark}
Note that our definition of optimality is ``sophisticated'' in the sense that it (correctly) accounts for how the rule $\delta$ affects the individual's behavior incentives ($\pi^*(\delta)\equiv (\pi_0^*(\delta), \ldots, \pi_{N-1}^*(\delta))$).  Furthermore, because we are analyzing the Stackelberg timing model, any rule that maximizes \eqref{dUtility} is \textit{globally optimal} among all classification rules in $\mathcal{D}$.  
\end{remark}

\section{Binary Action Settings $\mathcal{B}=\{0,1\}$ \label{Sec:Threshold}}

To clarify the logic behind our general result, we focus in this section on the canonical binary classification setting in which the individual has exactly two behaviors to choose from ($\mathcal{B}=\{0,1\}$).  One advantage of this focus is that the space of designer preferences is more easily interpretable, as illustrated in Table~\ref{Tab:DPayoff}.

\begin{table}[ht!]
    \centering
    \begin{tabular}{|c||c|c|} \hline
&\multicolumn{2}{c|}{Decision} \\ \hline
Behavior&$d_i=1$&$d_i=0$ \\ \hline \hline
\multirow{2}{*}{$\beta_i=1$}&$A_1^1$&$A_1^0$ \\
& (True Positive)&(False Negative) \\ \hline
\multirow{2}{*}{$\beta_i=0$}&$A_0^1$&$A_0^0$\\
& (False Positive) & (True Negative) \\ \hline
 \end{tabular}
 \caption{The Designer's Payoffs \label{Tab:DPayoff}}
\end{table}

In addition to reflecting the classic confusion matrix (\textit{e.g.,} \cite{BarocasHardtNarayanan23}), the payoffs in Table~\ref{Tab:DPayoff} can capture many classic models, four families of which are displayed in Table \ref{objectives}.  
\begin{table}[H]
\centering
 \begin{tabular}{|c||c|c|} \multicolumn{3}{c}{Accuracy} \\ \hline
&$d_i=1$&$d_i=0$ \\ \hline \hline
$\beta_i=1$&$\cellcolor{gray!30}A_1^1=1$ &$A_1^0=0$ \\ \hline
$\beta_i=0$&$A_0^1=0$&\cellcolor{gray!30}$A_0^0=1$ \\ \hline
\multicolumn{3}{c}{}
 \end{tabular} \,
 \begin{tabular}{|c||c|c|}  \multicolumn{3}{c}{Compliance} \\ \hline
&$d_i=1$&$d_i=0$ \\ \hline \hline
$\beta_i=1$&\cellcolor{gray!30} $A_1^1=1$ &\cellcolor{gray!30}$A_1^0=1$ \\ \hline
$\beta_i=0$&$A_0^1=0$&$A_0^0=0$ \\ \hline
\multicolumn{3}{c}{}
 \end{tabular}
  \begin{tabular}{|c||c|c|} \multicolumn{3}{c}{$p$-Precision} \\ \hline
&$d_i=1$&$d_i=0$ \\ \hline \hline
$\beta_i=1$&$\cellcolor{gray!40}A_1^1=1$ &$\cellcolor{gray!10}A_1^0=p$ \\ \hline
$\beta_i=0$&$A_0^1=0$&\cellcolor{gray!10}$A_0^0=p$ \\ \hline
 \end{tabular} \,
 \begin{tabular}{|c||c|c|}  \multicolumn{3}{c}{Predatory} \\ \hline
&$d_i=1$&$d_i=0$ \\ \hline \hline
$\beta_i=1$& $A_1^1=0$ &$A_1^0=0$ \\ \hline
$\beta_i=0$&$A_0^1=0$&\cellcolor{gray!30}$A_0^0=1$ \\ \hline
 \end{tabular}
 \caption{Four Families of Designer Preferences\label{objectives}}
\end{table}
\noindent The top row of Table \ref{objectives} represents two classical designer objectives.  The upper left matrix (labeled Accuracy), represents a designer who simply wants the assigned classification to be \textit{correct} ($d_i = \beta_i$).\footnote{See, \textit{e.g.}, the classical statistical decision framework under $0$--$1$ loss \citep{Savage54,Berger85}.}  The upper right matrix (labeled Compliance) represents a designer who simply wants the individual to comply ($\beta_i=1$).\footnote{For example, \citep{Becker68,Barro73,Ferejohn86}.}  

Turning to the bottom row of Table \ref{objectives}, the bottom left matrix (labeled $p$-Precision) represents situations in which the designer accepts some uncertainty with respect to $\beta_i$ if and only if individual $i$ is rewarded ($d_i=1$), where the precision parameter $p\in[0,1]$ (so that $A_1^1\ge A_1^0$ and $A_0^0\ge A_0^1$).\footnote{Examples include hiring, lending, and regulatory approval settings \citep[\textit{e.g.,}][]{Phelps72,Arrow73Discrimination,CoateLoury93}.}  The bottom right matrix in Table \ref{objectives} (labeled Predatory) represents situations in which the designer strictly benefits from punishing individual $i$ if and only if $i$ did not comply ($\beta_i=0$).\footnote{Potential examples include automated law enforcement \citep[\textit{e.g.,}][]{ChicagoAutomatedEnforcementReport22}.}  

\paragraph{Accuracy-Aligned Designer Preferences.}  We refer to the designer's payoff function, $u_D$, as being \textit{accuracy-aligned} if the designer's \textit{ex post} payoff is maximized by the individual being classified correctly (\textit{i.e.}, the designer weakly prefers true positives to false negatives and weakly prefers true negatives to false positives).  This notion is formally defined as follows.
\begin{definition}\label{Def:AccAligned}
The designer's payoff, $u_D$, is \textbf{accuracy-aligned} if
\[
A_1^1\geq A_1^0 \; \text{ \emph{and} } \; A_0^0\geq A_0^1. 
\]
\end{definition}
\noindent In words, an accuracy-aligned designer (weakly) prefers to reward a complier and to punish a noncomplier.  (All four families in Table~\ref{objectives} are accuracy-aligned.)  We refer to an environment $\mathcal{E}$ with $\mathcal{B}=\{0,1\}$ as \textbf{aligned} if $u_D$ is accuracy-aligned, and denote the set of aligned environments by $\mathscr{E}^{A} \subset \mathscr{E}$.  In order to state our first result, we further refine our definition of $1$-cut (\textit{i.e.}, threshold) rules.

\paragraph{Two Subfamilies of $1$-Cut (Threshold) Rules.}  The set $\mathcal{T}^1$ contains all threshold rules, of which there are two subfamilies, which we refer to as \textit{right-tailed} and \textit{left-tailed}. The rule $\delta \in \mathcal{D}$ is a \textbf{right-tailed threshold rule} if there exists a single threshold value, $\tau \in \overline{\mathbf{R}}$, such that:\footnote{We use $\overline{\mathbf{R}}$ to denote the extended real line: $\overline{\mathbf{R}}=\mathbf{R} \cup \{\pm \infty\}$. When $\tau\in \{\pm \infty\}$, the rule is an (a.e.) constant and deterministic rule, and the union of these two functions is equal to $\mathcal{T}^0 \subset \mathcal{T}^1$.  As a matter of terminology, both elements of $\mathcal{T}^0$ are simultaneously right- and left-tailed threshold rules.}
\begin{eqnarray*}
\delta(s) & = & \begin{cases}
    0 \text{ a.e. } & \text{if } s < \tau, \\
    1 \text{ a.e. } & \text{if } s \geq \tau,
\end{cases}
\end{eqnarray*}
and, similarly, $\delta$ is a \textbf{left-tailed threshold rule} if there exists $\tau \in \overline{\mathbf{R}}$ such that 
\begin{eqnarray*}
\delta(s) &=& \begin{cases}
    1 \text{ a.e. } & \text{if } s \leq \tau, \\
    0 \text{ a.e. } & \text{if } s > \tau.
\end{cases}
\end{eqnarray*}
\noindent Right-tailed and left-tailed threshold rules are both familiar: The right-tailed $\tau$-threshold rule rewards $i$ if and only if $i$'s score, $s_i$, meets or exceeds the threshold $\tau$, and the left-tailed $\tau$-threshold rule rewards $i$ if and only if $s_i$ does not exceed $\tau$. Our terms for these two families are purposely drawn from the terminology of one-sided hypothesis tests.  We denote the set of right-tailed threshold rules by $\mathcal{T}^R \subset \mathcal{D}$, and the set of left-tailed threshold rules by $\mathcal{T}^L \subset \mathcal{D}$ (and $\mathcal{T}^1 \equiv \mathcal{T}^R \cup \mathcal{T}^L$).

\paragraph{The Designer's Marginal Value Function.}  The logic of Theorem \ref{quotaTheorem} relies on the designer's \textbf{marginal value} function for any rule $\delta \in \mathcal{D}$:
\begin{equation}
\label{Eq:BinaryMarginalValue}
W(s; \delta)=\tilde{X}(\delta) \cdot g_1(s)+\tilde{Y}(\delta) \cdot g_0(s),
\end{equation}
where the coefficients $\tilde{X}(\delta),\tilde{Y}(\delta)$ are the designer's marginal values of the compliers' and noncompliers' reward probabilities, respectively.\footnote{The exact characterizations of these functions are presented in Appendix~\ref{appProofs}. Both $\tilde{X}(\delta)$ and $\tilde{Y}(\delta)$ depend on the environment, $\mathcal{E}$, but Theorem \ref{quotaTheorem} implies that this notation is sufficient for our purposes in this article.}

The heart of the proof of Theorem \ref{quotaTheorem} is the fact that any optimal rule for environment $\mathcal{E}$ (\textit{i.e.}, $\delta^*(\mathcal{E})$) is defined almost everywhere in $\mathbf{R}$ in terms of its marginal value function $W(s; \delta^*)$ as follows:
\[
\delta^*(s) = \begin{cases}
1 & \text{ if } W(s; \delta^*) > 0,\\
0 & \text{ if } W(s; \delta^*) < 0.
\end{cases}
\]
As mentioned above, Assumption \ref{NbehaviorAss} implies that $g_0$ and $g_1$ satisfy the MLRP.  Accordingly, it follows that $W$ crosses zero at most once, implying that some single threshold rule is always optimal. The following (which is a corollary of our main result, Theorem \ref{Nbound}) states this formally.

\begin{theorem}
\label{quotaTheorem}
For every environment $\mathcal{E}$ with two behaviors ($\mathcal{B}=\{0,1\}$),
\[
O(\mathcal{E}) \cap \mathcal{T} \neq \emptyset,
\]
and there is a nonempty open set of \emph{aligned} environments, $\mathscr{E}^{L} \subset \mathscr{E}^{A} \subset \mathscr{E}$, such that
\[
\mathcal{E} \in \mathscr{E}^{L} \;\;\Rightarrow\;\; O(\mathcal{E}) \cap \mathcal{T}^R \, = \; \emptyset.
\]
\end{theorem}
\begin{proof}
All proofs are contained in Appendix~\ref{appProofs}.
\end{proof}
As discussed above, the surprising aspect of Theorem~\ref{quotaTheorem} is its second conclusion: not only can a left-tailed threshold rule be optimal, there are many environments in which \textbf{no} right-tailed threshold rule is optimal. Furthermore, there exist \textit{aligned} environments---settings in which the designer values accuracy---in which no right-tailed threshold rule is optimal. The following example exhibits exactly this, for an explicitly accuracy-maximizing designer.

\begin{example}
\label{Ex:LeftTailedOptimalAccuracy}
Consider the environment $\mathcal{E}$ defined as follows:\footnote{Throughout,
$\mathrm{Normal}(\mu,\sigma)$ denotes the normal distribution with mean $\mu$ and
\emph{standard deviation} $\sigma$.}
\begin{eqnarray*}
\mathcal{B} & = & \{0,1\},\\
r & = & 4,\\
c_i & \sim & \mathrm{Normal}(1/2,\,1/2),\\
s_i \mid \beta_i & \sim & \mathrm{Normal}(\beta_i,\,1), \text{ and}\\
u_D & = & (A_1^1,A_1^0,A_0^1,A_0^0) = (1,0,0,1).   \;\;\;\;\; \text{($D$ is Accuracy-Maximizing)}
\end{eqnarray*}
The \emph{sincere} compliance rate---the fraction of individuals who would comply even absent any reward incentive, namely those whose compliance cost is nonpositive ($c_i\le 0$)---is $F(0)=16\%$ in $\mathcal{E}$. Table~\ref{Tab:NegativeThresholdGlobalAccuracy} reports the most accurate right-tailed and left-tailed threshold rules in this environment, together with the equilibrium confusion-matrix cells (true and false positives and negatives) induced by the two rules.

\begin{table}[ht!]
\centering
\begin{tabular}{|l||c|c|} \hline
& \textbf{Right-Tailed Threshold} & \textbf{Left-Tailed Threshold} \\
& $\tau^*=-0.26$ & $\tau^*=-1.55$ \\ \hline\hline
\textbf{Rewarded signals} & $[-0.26,\infty)$ & $(-\infty,-1.55]$ \\ \hline
\textbf{Accuracy}         & 85\% & 87\% \\ \hline
\textbf{Compliance}       & 91\% & 7\% \\ \hline
\textbf{True positives}   & 82\% & $\approx\!0\%$ \\ \hline
\textbf{False negatives}  & 9\%  & 7\% \\ \hline
\textbf{False positives}  & 5\%  & 6\% \\ \hline
\textbf{True negatives}   & 4\%  & 87\% \\ \hline
\end{tabular}
\caption{Example~\ref{Ex:LeftTailedOptimalAccuracy}: maximally accurate right- and left-tailed threshold rules. \label{Tab:NegativeThresholdGlobalAccuracy}}
\end{table}
The most accurate threshold rule is a left-tailed rule and therefore, by Theorem~\ref{quotaTheorem}, it is at least as accurate as any rule in $\mathcal{D}$.  The most accurate right-tailed threshold induces very high compliance (91\%), and the most accurate left-tailed rule induces very low compliance (7\%), which demonstrates the point raised in the discussion following Equation \eqref{Eq:BinaryMarginalValue} above: the accuracy of any rule $\delta$ depends on both how accurately each signal $s$ is mapped into $\{0,1\}$ by $\delta$ \textit{and} the compliance rate induced by the rule, $\pi_1^*(\delta)$.   
\end{example}
\noindent Example~\ref{Ex:LeftTailedOptimalAccuracy} shows that depressing compliance through a left-tailed threshold can raise overall accuracy---even though the classifier's interim accuracy could be improved---when sincere compliance is low.

\paragraph{The Power of Commitment.}  Example~\ref{Ex:LeftTailedOptimalAccuracy} is an example of a designer's value from \emph{ex ante} commitment \citep{KydlandPrescott77}. For any fixed population, the right-tailed Neyman--Pearson rule \citep{KarlinRubin56} \textit{is} accuracy-maximizing and, after observing the individual's score, the population is indeed fixed.  Accordingly, a designer free to revise the rule after the population's behavior is realized would abandon the globally optimal left-tailed rule and adopt the classic (interim-optimal) right-tailed rule, implying that the global optimum achieved by the left-tailed rule can be sustained in equilibrium only if the designer has the ability to commit to it \textit{ex ante}.\footnote{In game-theoretic terms, the designer's commitment power renders sequentially rational a strategy that would not be sequentially rational if the designer could alter the classifier after the individual chose $\beta$.  Of course, this is a familiar issue in moral hazard situations, so we note it and set it to the side for this article.}

Of course, Example \ref{Ex:LeftTailedOptimalAccuracy} does \textit{not} violate the Neyman--Pearson lemma. Rather, the difference between the classical binary testing problem---under which the optimal rule always includes a right-tailed threshold rule---and the second conclusion of Theorem \ref{quotaTheorem} is reflective of commitment power.  Specifically, in the classical version of the problem, the \textit{individual has the power to publicly commit to his or her behavior prior to the designer choosing his or her rule}. In other words, the contrast between the \textit{ex ante} optimality of a left-tailed threshold rule and the \emph{ex post} optimality of the right-tailed test represents the designer's credible commitment problem in this setting.

\subsection{The Role of Adverse Selection}  The optimality of the left-tailed threshold is ultimately a symptom of \emph{adverse selection}. Our model confronts the designer with two classical principal--agent frictions at once---moral hazard and adverse selection---and we isolate the role of adverse selection by removing it. Specifically, we drop the running assumption that $c_i$ has full support on $\mathbf{R}$ and suppose instead that the individual's cost is a commonly known point mass, $\Pr[c_i=\hat{c}]=1$ for some $\hat{c} \in \mathbf{R}$. 

We refer to the designer's preferences as \textbf{compliance-oriented} if (1) $D$ values correctly rewarding a complier (true positive) at least as much as correctly punishing a noncomplier (true negative), $A_1^1\ge A_0^0$, and (2) $D$'s preferences are \textit{strictly} accuracy-aligned: $A_1^1>A_1^0$ and $A_0^0>A_0^1$. Many applied models assume that the designer's preferences are compliance-oriented, including classic accuracy-maximizing preferences ($A_1^1=A_0^0=1$, $A_0^1=A_1^0=0$).\footnote{Note that, as a technical matter, purely compliance-maximizing preferences ($A_1^1=A_1^0=1$, $A_0^0=A_0^1=0$) are \textit{not} ``compliance-oriented,'' because these preferences satisfy accuracy alignment only weakly, rather than strictly. However, it is fairly simple to show that some right-tailed classifier is optimal for a compliance-maximizing designer regardless of whether $c_i$ is known \textit{ex ante} or not.}
\begin{proposition}
\label{prop:obs}
Suppose that $c_i=\hat{c}\in\mathbf{R}$ with probability~1. Then $\delta^*$ is globally optimal for a compliance-oriented designer only if $\delta^*$ is a right-tailed threshold rule.
\end{proposition}
Before continuing, it is useful to note that Proposition \ref{prop:obs}'s hypothesis that the individual's cost is known sets aside adverse selection, but the optimal rule will still depend on the signal distributions, $G$: this reflects the fact that, even when the cost is known, the designer in our framework still faces a moral hazard problem.  In other words, knowledge of $c_i$ is not the same as directly conditioning on the individual's true behavior, $\beta_i$.

\subsection{Exogenous Quota Constraints \label{Sec:Quotas}}

Before continuing, we now introduce an exogenous \textit{quota}, representing an upper bound on the \textit{ex ante} equilibrium probability that the individual is rewarded (\textit{i.e.}, an upper bound on $\Pr[d_i=1]$).  We allow for this as a robustness check: quota constraints frequently arise in settings such as admissions and hiring, where the number of positive outcomes is limited by capacity. We denote the maximum share of individuals the designer may reward by $q \in (0,1]$, which we assume throughout is exogenous and common knowledge.\footnote{Note that $q=1$ represents any situation in which the designer is unconstrained.} For any $\delta\in \mathcal{D}$, define the \textit{ex ante} expected probability that the individual is rewarded in equilibrium by $\delta$ (referred to as $\delta$'s \textbf{reward probability}) as follows:
\begin{equation}
\label{quotaEq}
v(\delta; \mathcal{E}) \equiv \sum_{\beta \in \mathcal{B}} \pi_\beta^*(\delta; \mathcal{E}) \cdot S_\beta(\delta; \mathcal{E}).
\end{equation}
With this in hand, the designer's quota constraint requires that $\delta$ satisfy $v(\delta) \leq q$.

\begin{definition}
A classification rule $\delta$ \textbf{satisfies quota} $q \in (0,1]$ if
\[
v(\delta) \leq q.
\]
\end{definition}
For any environment $\mathcal{E}$, the set of all classification rules that satisfy quota $q$ in $\mathcal{E}$ is denoted by $\mathcal{D}_q(\mathcal{E}) \subseteq \mathcal{D}$, and the set of all classification rules that are optimal, given $\mathcal{E}$ and satisfaction of quota $q$, is denoted by $O_q(\mathcal{E})$.\footnote{Note that $q=1 \Rightarrow O_q(\mathcal{E})=O(\mathcal{E})$ and $q=1 \Leftrightarrow \mathcal{D}_q(\mathcal{E}) = \mathcal{D}$.}

\begin{proposition}\label{Pr:BinaryQuota}
There exist a quota $q\in(0,1)$ and a nonempty open set of two-behavior
environments $\mathscr{E}^q\subset\mathscr{E}$ such that, for each
$\mathcal{E}\in\mathscr{E}^q$,
\[
  O_q(\mathcal{E})\cap\mathcal{T}=\emptyset
  \qquad\text{and}\qquad
  O_q(\mathcal{E})\cap\mathcal{T}^2\neq\emptyset .
\]
\end{proposition}

Proposition~\ref{Pr:BinaryQuota} shows that the single-threshold conclusion of the unconstrained binary model does not survive a binding quota: across an open set of two-behavior environments, no threshold rule is optimal while some two-cut rule is. A binding quota thus raises the complexity of the optimal rule by exactly one cut, even though the individual still chooses between only two behaviors. The following example exhibits such an environment; the discussion afterward explains why a single threshold cannot serve the designer once the quota binds.


\begin{example}
\label{Ex:QuotaTwoCut}
Consider the environment $\mathcal{E}$ defined as follows:
\begin{eqnarray*}
\mathcal{B} & = & \{0,1\},\\
r & = & 3,\\
c_i & \sim & \mathrm{Normal}(-1/4,\,1),\\
s_i \mid \beta_i & \sim & \mathrm{Normal}(2\beta_i,\,1),\\
u_D & = & (A_1^1,A_1^0,A_0^1,A_0^0) = (1,0,0,1), \quad \text{and}\\
q & = & 1/2.
\end{eqnarray*}
The designer maximizes accuracy and may reward at most half of all individuals in equilibrium. Without the quota, the optimal rule in this environment is a right-tailed threshold that achieves 95.6\% accuracy. Table~\ref{Tab:QuotaTwoCut} compares the most accurate threshold rule that satisfies the quota with two two-cut rules. The first rewards signals in $[0.556,\,2.289]$ (an inner two-cut rule). The second punishes signals in $(-0.674,\,1.911)$ (an outer two-cut rule).

\begin{table}[ht!]
\centering
\resizebox{\textwidth}{!}{%
\begin{tabular}{|l||c||c|c|} \hline
& \textbf{Best Threshold} & \textbf{Inner Two-Cut} & \textbf{Outer Two-Cut} \\
& $\tau^*=1.949$ & $(\tau_L^*,\tau_H^*)=(0.556,2.289)$ & $(\tau_L^*,\tau_H^*)=(-0.674,1.911)$ \\ \hline\hline
\textbf{Rewarded signals} & $[1.949,\infty)$ & $[0.556,2.289]$ & $\mathbf{R}\setminus(-0.674,1.911)$ \\ \hline
\textbf{Accuracy}         & 53.9\% & 56.7\% & 56.7\% \\ \hline
\textbf{Compliance}       & 95.9\% & 84.9\% & 84.9\% \\ \hline
\textbf{Reward rate} $v$  & 50\% & 50\% & 50\% \\ \hline
\textbf{Reward prob.\ $(S_0,S_1)$} & $(0.026,0.520)$ & $(0.278,0.539)$ & $(0.278,0.539)$ \\ \hline
\textbf{Incentive gap $S_1-S_0$}   & 0.495 & 0.261 & 0.261 \\ \hline
\textbf{False negatives}  & 46.0\% & 39.1\% & 39.1\% \\ \hline
\end{tabular}%
}
\caption{Example~\ref{Ex:QuotaTwoCut}: under a $50\%$ quota, two two-cut rules are optimal and both are strictly more accurate than every threshold rule. \label{Tab:QuotaTwoCut}}
\end{table}

Both two-cut rules achieve 56.7\% accuracy, and every threshold rule that satisfies the quota achieves at most 53.9\%.\footnote{We computed the optimum numerically, by maximizing the designer's payoff over the set of achievable pairs $(S_0,S_1)$ subject to $v\leq q$, and confirmed it by direct search over threshold, inner two-cut, and outer two-cut rules.} Thus $O_q(\mathcal{E})\cap\mathcal{T}=\emptyset$: with a binding quota, the designer requires two cuts even though the individual has only two behaviors.
\end{example}

\paragraph{Why the quota requires a second cut.} The individual responds to a rule only through the incentive gap, $S_1-S_0$: this gap alone determines the compliance rate. The quota, on the other hand, restricts how many individuals the designer rewards. A designer facing a binding quota therefore has two things to choose: the strength of the incentive to comply, and the number of individuals rewarded. A threshold rule has one parameter and cannot set both.

Example~\ref{Ex:QuotaTwoCut} shows how this matters. The best threshold that satisfies the quota induces 95.9\% compliance. Because at most half of all individuals can be rewarded, this rule necessarily punishes many compliers: 46.0\% of the population are compliers who are punished. The designer would prefer a weaker incentive, which lowers compliance and so lowers the number of compliers competing for a fixed number of rewards. Threshold rules cannot deliver this. The two right-tailed thresholds that produce the same incentive gap as the optimal two-cut rule ($S_1-S_0=0.261$, and so 84.9\% compliance) reward either 95.6\% of individuals, which violates the quota, or 22.6\% of individuals, which leaves most of the quota unused and achieves only 37.6\% accuracy. The two-cut rules weaken the incentive by rewarding signals that noncompliers often produce, while still rewarding exactly half of all individuals. False negatives fall from 46.0\% to 39.1\% of the population, and this accounts for the gain in accuracy.

\paragraph{Why the inner and outer rules are both optimal.} The equal performance of the two rules in Table~\ref{Tab:QuotaTwoCut} is not a coincidence. Neither the individual nor the designer cares about which signals are rewarded. Each cares only about the probability that a complier is rewarded, $S_1$, and the probability that a noncomplier is rewarded, $S_0$. The individual's choice depends only on $S_1-S_0$, and the designer's payoff and the quota depend only on $S_1$, $S_0$, and that choice. Any two rules that produce the same pair $(S_0,S_1)$ therefore produce the same behavior, the same reward rate, and the same payoff for the designer. The inner and outer rules in Example~\ref{Ex:QuotaTwoCut} are two ways of producing the same pair: a band of intermediate signals, and the two tails outside a wider band, can carry the same probability under both $g_0$ and $g_1$.

With two behaviors this is always possible, as the following remark states.

\begin{remark}\label{Rem:InnerOuter}
Let $\mathcal{B}=\{0,1\}$. Every pair $(S_0,S_1)$ that is achieved by some rule in $\mathcal{D}$ is achieved by an inner two-cut rule and by an outer two-cut rule. Consequently, whenever some two-cut rule is optimal given quota $q$, an inner two-cut rule and an outer two-cut rule are both optimal.
\end{remark}

\begin{proof}
Let $\mathcal{P}=\{(S_0(\delta),S_1(\delta)):\delta\in\mathcal{D}\}$. By Lemma~\ref{lem:interior}, every point of $\mathcal{P}$ is achieved by a rule that rewards a single interval, that is, by an inner two-cut rule (possibly with a cut at $\pm\infty$). For any rule $\delta$, the rule $1-\delta$ achieves $(1-S_0(\delta),\,1-S_1(\delta))$, so $(S_0,S_1)\in\mathcal{P}$ if and only if $(1-S_0,\,1-S_1)\in\mathcal{P}$. Now fix $(S_0,S_1)\in\mathcal{P}$. Then $(1-S_0,\,1-S_1)\in\mathcal{P}$ is achieved by an inner two-cut rule $\delta^I$, and $1-\delta^I$ is an outer two-cut rule that achieves $(S_0,S_1)$. The second statement follows because the designer's payoff and the reward rate depend on a rule only through $(S_0,S_1)$.
\end{proof}

\noindent The remark does not extend to more than two behaviors. With $N\geq 3$ behaviors, a rule's success probabilities form a vector in $\mathbf{R}^N$, and two-cut rules do not achieve every such vector. The inner and outer rules in Examples~2 and~3 achieve different success probabilities and perform differently.

\section{The General Model\label{Sec:GeneralModel}}

We now turn to our main result and allow for the number of behaviors to be any integer $N\geq 2$.  After presenting our main result (Theorem \ref{Nbound}), we then interpret it in terms of manipulation/cheating in Section ~\ref{Sec:Examples}.  

\subsection{The General $N$-Behavior Bound\label{Sec:Nbound}}

We consider situations in which the individual has $N\geq 3$ behaviors to choose from.  Faced with more than two possible behaviors, the individual's incentive compatibility calculations are still effectively threshold rules (with respect to $c_i$, weighted by $\kappa$), but in general these threshold rules are more complicated than in the baseline binary classification case considered above, involving as many as $N$ intervals of $\mathbf{R}$.

Specifically, for any classification rule $\delta \in \mathcal{D}$, reward $r$, marginal cost vector $\kappa$, and pair of distinct behaviors, $\beta\neq \beta' \in \mathcal{B}$, the cost at which $i$ is indifferent between $\beta$ and $\beta'$ is well-defined (because $\kappa_\beta\neq\kappa_{\beta'}$):
\begin{equation}\label{Eq:IndiffCost}
c(\beta, \beta'; \delta,r,\kappa) \equiv \frac{r \cdot \left(S_\beta(\delta)-S_{\beta'}(\delta)\right)}{\kappa_\beta-\kappa_{\beta'}}.
\end{equation}
Then, defining\footnote{We adopt the convention that $\underline{c}_\beta(\delta,r,\kappa)= - \infty$ when it is undefined and $\overline{c}_\beta(\delta,r,\kappa)= + \infty$ when it is undefined. These cases arise only at the extremes of the cost ordering: the highest-$\kappa$ behavior has no higher-$\kappa$ alternative to bound it from below, so its interval of optimal costs extends to $-\infty$, and the lowest-$\kappa$ behavior---noncompliance, with $\kappa_0=0$---has no lower-$\kappa$ alternative to bound it from above, so its interval extends to $+\infty$.}
\begin{eqnarray*}
\underline{c}_\beta(\delta,r,\kappa) & \equiv & \max_{\{\beta' \in \mathcal{B}:\,\kappa_{\beta'}>\kappa_\beta\}} \big[ c(\beta, \beta'; \delta,r,\kappa) \big], \;\;\; \text{ and}\\
\overline{c}_\beta(\delta,r,\kappa) & \equiv & \min_{\{\beta' \in \mathcal{B}:\,\kappa_{\beta'}<\kappa_\beta\}} \big[ c(\beta, \beta'; \delta,r,\kappa) \big],
\end{eqnarray*}
it follows that, given $\delta$, $r$, and $c_i$, behavior $\beta$ is optimal for $i$ if and only if:
\begin{equation}
\label{behavioralGeneral}
c_i \in \big[\underline{c}_\beta(\delta,r,\kappa),\, \overline{c}_\beta(\delta,r,\kappa)\big],
\end{equation}
and the equilibrium probability $i$ chooses behavior $\beta \in \mathcal{B}$, given $\delta$, is:
\[
\pi^*_\beta(\delta; \mathcal{E})=\max\bigg\{ 0,\, F\left(\overline{c}_\beta(\delta,r,\kappa)\right) \, - \, F\left(\underline{c}_\beta(\delta,r,\kappa)\right) \bigg\}. 
\]

To see where \eqref{behavioralGeneral} comes from, note that a type-$c_i$ individual facing rule $\delta$ chooses the behavior that maximizes his expected payoff $r\,S_\beta(\delta)-\kappa_\beta c_i$. Viewed as a function of the cost type $c_i$, this is a collection of affine functions---one per behavior---with intercept $r\,S_\beta(\delta)$ and slope $-\kappa_\beta$. The individual's optimal choice therefore traces the \emph{upper envelope} of these lines: because behaviors with larger $\kappa$ have steeper (more negative) slopes, they are chosen by lower-cost types (including the negative-cost types who find the behavior intrinsically attractive), and behaviors with smaller $\kappa$ by higher-cost types. The cost line $\mathbf{R}$ is thus partitioned into at most $N$ intervals, one per behavior, ordered by $\kappa$. The indifference cost \eqref{Eq:IndiffCost} is exactly the crossing point of the lines for $\beta$ and $\beta'$, so behavior $\beta$ is optimal between the cost $\underline{c}_\beta$ at which it overtakes the next-steeper behavior and the cost $\overline{c}_\beta$ at which the next-flatter behavior overtakes it. The equilibrium share $\pi^*_\beta$ is then the $F$-probability of that interval---and zero when the interval is empty, i.e., when $\beta$ never lies on the upper envelope.

\subsection{The Main Result}

Our main result states that, for any designer payoff function $u_D$, there is an optimal rule for $D$ requiring no more than $N-1$ cuts.
\begin{theorem}
\label{Nbound}
For every environment $\mathcal{E}$ with $N$ behaviors ($\mathcal{B}=\{0,1,\ldots,N-1\}$),
\[
O(\mathcal{E}) \cap \mathcal{T}^{N-1} \neq \emptyset
\]
\end{theorem}
\noindent As described above, Theorem~\ref{quotaTheorem} is a corollary of Theorem~\ref{Nbound} (with $N=2$). It is important to remember that while Theorem~\ref{Nbound} establishes an upper bound on the number of cuts, it does not guarantee that an optimal rule \textit{must} have $N-1$ cuts.

\paragraph{Why the bound holds.} The argument separates the \emph{incentive} problem from the \emph{classification} problem. Group the designer's feasible success-probability profiles $S=(S_\beta)_{\beta\in\mathcal{B}}$ into \emph{slices}, where a slice collects all profiles that share the same vector of gaps $e_\beta=S_\beta-S_0$. Because the individual's behavior depends on the rule only through these gaps (Lemma~\ref{Sreduction}), the equilibrium prevalences $\pi_\beta$ are constant along a slice; the only freedom left within a slice is a single scalar $t=S_0$ that raises or lowers every behavior's reward probability in lockstep. Holding the prevalences fixed, the designer's expected payoff is \emph{linear} in $t$, with slope $\Lambda(e)=\sum_\beta\pi_\beta\,(A_\beta^1-A_\beta^0)$ (Lemma~\ref{lem:slice}). A linear function on a closed interval is maximized at an endpoint, so the designer can always do at least as well at one of the two ends of the slice as anywhere inside it. Those endpoints are the \emph{extreme} feasible profiles, and an extreme profile is attained by a bang-bang rule whose reward region is carved out by the sign of a single function---a linear combination of the $N$ behavior densities (Lemma~\ref{lem:endpoint}). Assumption~\ref{NbehaviorAss} caps the number of sign changes of any such combination at $N-1$, so that rule has at most $N-1$ cuts. Starting from any optimal rule, then, moving to the better endpoint of its slice weakly improves the designer's payoff and lands on a rule of at most $N-1$ cuts.

\section{Cheating: Two $N=3$ Examples \label{Sec:Examples}}

In this section, we make Theorem \ref{Nbound} tangible through two examples: in each, the individual has 3 behaviors to choose between ($\mathcal{B}=\{0,1,2\}$).  For ease of discussion, we refer to $\beta_i=0$ as non-compliance, $\beta_i=1$ as compliance, and $\beta_i=2$ as \textit{cheating}.  In both examples, the designer is presumed to be indifferent between the individual not complying ($\beta_i=0$) or cheating ($\beta_i=2$) and otherwise be interested in accuracy-maximization, as displayed in Table~\ref{Tab:TwoCutExampleDesignerPayoffs}.
\begin{table}[hbtp]
\centering
\begin{tabular}{|c||c|c|} \hline
& $d_i=1$ & $d_i=0$ \\ \hline\hline
Compliance ($\beta_i=1$)    & \cellcolor{gray!30}$A_1^1=1$ & $A_1^0=0$ \\ \hline
Noncompliance ($\beta_i=0$) & $A_0^1=0$ & \cellcolor{gray!30}$A_0^0=1$ \\ \hline
Cheating ($\beta_i=2$)      & $A_2^1=0$ & \cellcolor{gray!30}$A_2^0=1$ \\ \hline
\end{tabular}
\caption{Accuracy-Maximizing Preferences with Cheating\label{Tab:TwoCutExampleDesignerPayoffs}}
\end{table}

In both examples, we assume that the conditional signal distribution when the individual cheats ($\beta_i=2$) lies between the conditional signal distributions for non-compliance and compliance, so that it is more difficult to statistically distinguish true compliance ($\beta_i=1$) from cheating ($\beta_i=2$), than it is to distinguish true compliance from true non-compliance.\footnote{Formally, the examples assume that $s_i\mid \beta_i=1$ first order stochastically dominates $s_i\mid \beta_i=2$, which first order stochastically dominates $s_i\mid \beta_i=0$.  Both examples' signal distributions satisfy Assumption~\ref{NbehaviorAss}.} By Theorem~\ref{Nbound}, we know that there must be an optimal rule for the designer that involves no more than 2 cuts (\textit{i.e.}, a $\delta^* \in \mathcal{T}^2$).  

In each example, we describe an optimal two-cut rule.  The orientation of the optimal rules in the two examples differ, however.  In the first example (Example \ref{Ex:OuterTwoCut}), the optimal rule rewards all signals that are sufficiently low \textit{or} sufficiently high, but punishes an open interval of intermediate signals.  We refer to such a rule as an \textbf{outer two-cut rule}.  Because cheating ($\beta_i=2$) produces signals that are intermediate to those produced by true compliance ($\beta_i=1$) and true non-compliance ($\beta_i=0$), an outer two-cut rule \textit{reduces the individual's incentive to cheat}.  In the second example (Example~\ref{Ex:InnerTwoCut}), the optimal rule involves rewarding all and only signals lying in a bounded open interval, and punishes signals that are either too small or too large, which we refer to as an \textbf{inner two-cut rule}.  From the same logic as described for the first example, an inner two-cut rule \textit{increases} the individual's incentive to cheat.  

\begin{example}
\label{Ex:OuterTwoCut}
Suppose that $\mathcal{B}=\{0,1,2\}$, the designer's payoffs are as described in Table~\ref{Tab:TwoCutExampleDesignerPayoffs}, and consider the following environment:
\begin{eqnarray*}
r &=& 3,\\ 
c_i & \sim & \mathrm{Normal}(0,\,1),\\
\kappa & = & (\kappa_0,\kappa_1,\kappa_2) = (0,1,0.4), \quad\text{and}\\
s_i \mid \beta_i &\sim& \begin{cases}
\mathrm{Normal}(0,\,1) & \text{ for } \beta = 0,\\
\mathrm{Normal}(1.75,\,1) & \text{ for } \beta = 2,\\
\mathrm{Normal}(2,\,1) & \text{ for } \beta = 1.
\end{cases}
\end{eqnarray*}
Every left-tailed threshold rule is dominated by the right-tailed threshold with threshold $\tau^*=1.11$, and every inner two-cut rule is dominated by the outer two-cut rule that assigns the
negative outcome to signals on $(-.04,\,1.28)$. This outer two-cut rule is strictly more accurate than the most accurate threshold rule, so by Theorem~\ref{Nbound} the global optimum is a two-cut rule. In fact, a numerical search over the entire two-cut family---which by Theorem~\ref{Nbound} contains the global optimum---confirms that this $(-.04,\,1.28)$-outer rule \emph{is} that optimum.  Figure~\ref{Fig:TwoRulesWithCheatingOuter} displays both rules together with the three conditional signal
densities.\footnote{Solid: compliers; short-dash: cheaters; long-dash: noncompliers.}

\begin{figure}[ht!]
\centering
\framebox{
\begin{tabular}{cc}
\includegraphics[scale=0.55]{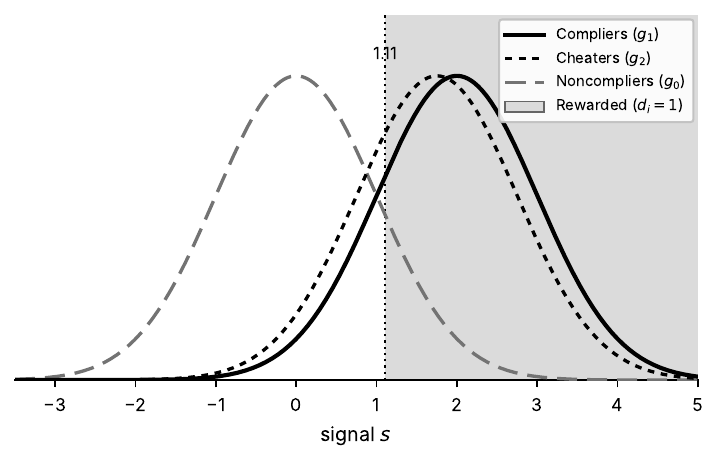} &
\includegraphics[scale=0.55]{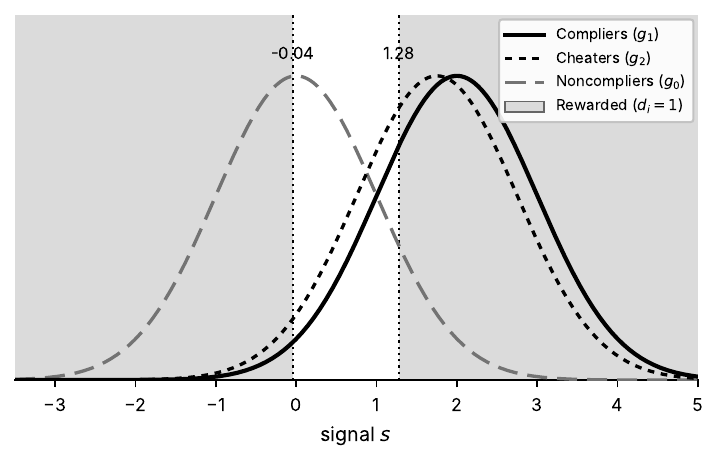}\\
\textbf{Optimal one-cut rule} & \textbf{Better two-cut rule}
\end{tabular}
}
\caption{Comparing Threshold and Outer Two-Cut Rules
\label{Fig:TwoRulesWithCheatingOuter}}
\end{figure}

\begin{table}[ht!]
\centering
\resizebox{\textwidth}{!}{%
\begin{tabular}{|l||c||c|} \hline
& \textbf{Most Accurate Threshold} & \textbf{Outer Two-Cut Rule} \\
& $\tau^*=1.11$ & $(\tau_L^*,\tau_H^*)=(-0.04,1.28)$ \\ \hline\hline
\textbf{Rewarded signals} & $[1.11,\infty)$ & $\mathbf{R}\setminus(-0.04,1.28)$ \\ \hline
\textbf{Accuracy}   & 61.7\% & 62.1\% \\ \hline
\textbf{Compliance} & 64.5\% & 63.2\% \\ \hline
\textbf{Cheating}   & 35.5\% & 20.9\% \\ \hline
\textbf{Reward prob.\ $(S_0,S_1,S_2)$} & $(0.133,0.813,0.739)$ & $(0.584,0.785,0.718)$ \\ \hline
\textbf{Prevalence $(\pi_0,\pi_1,\pi_2)$} & $(0.000,0.645,0.355)$ & $(0.159,0.632,0.209)$ \\ \hline
\end{tabular}%
}
\caption{Example~\ref{Ex:OuterTwoCut}: most accurate threshold vs.\ the optimal outer two-cut rule. \label{Tab:OuterTwoGlobalAccuracy}}
\end{table}

The outer two-cut rule essentially shifts some of the success probability from $\approx (1.11,1.28)$ to $(-\infty, -.04)$.  This reduces the individual's marginal return from cheating ($\beta_i=2$), reducing the proportion of cheating in equilibrium from 35.5\% to 20.9\%.  While this muddies the informativeness of \textit{low} signals relative to the distribution induced by the most accurate threshold rule, this is offset by the increased separation in the induced (equilibrium) signal distribution through the reduction of the induced base rate of cheating.

\end{example}

As described above, we now present another example in which the optimal rule is a two-cut rule.  While both examples suppose that the designer's payoffs are as described in Table~\ref{Tab:TwoCutExampleDesignerPayoffs}, the two environments differ in several respects.  In Example \ref{Ex:InnerTwoCut}, the individual faces (1) a higher expected compliance cost with a smaller variance, (2) a larger cheating marginal cost ($\kappa_2$), (3) higher stakes from classification ($r$), and (4) a signal generated by cheating ($\beta_i=2$) that is more easily distinguished from the one generated by true compliance ($\beta_i=1$).  In Example~\ref{Ex:InnerTwoCut}, we show that these differences lead to the designer's optimal rule being an \textit{inner} rather than an outer two-cut rule.

\begin{example}
\label{Ex:InnerTwoCut}
Suppose that $\mathcal{B}=\{0,1,2\}$, the designer's payoffs are as described in Table~\ref{Tab:TwoCutExampleDesignerPayoffs}, and consider the following environment:
\begin{eqnarray*}
r &=& 4,\\
c_i & \sim & \mathrm{Normal}(1/2,\,1/2),\\ 
\kappa & = & (\kappa_0,\kappa_1,\kappa_2) = (0,1,0.6), \quad\text{and}\\
s_i \mid \beta_i &\sim& \begin{cases}
\mathrm{Normal}(0,\,1) & \beta = 0,\\
\mathrm{Normal}(1.5,\,1) & \beta = 2,\\
\mathrm{Normal}(2,\,1) & \beta = 1.
\end{cases}
\end{eqnarray*}
Here, the accuracy-maximizing threshold rule is \textit{left}-tailed, with threshold $\tau^*=-1.5$. The inner two-cut rule that assigns the positive outcome to signals on $[0.85,\,1.08]$ yields higher accuracy in equilibrium, so by Theorem~\ref{Nbound} the global optimum is a two-cut rule; a numerical search over the two-cut family confirms that this $[0.85,\,1.08]$ inner rule is the optimum.
Figure~\ref{Fig:TwoRulesWithCheatingInner} displays both rules with the conditional densities.

\begin{figure}[ht!]
\centering
\framebox{
\begin{tabular}{cc}
\includegraphics[scale=0.55]{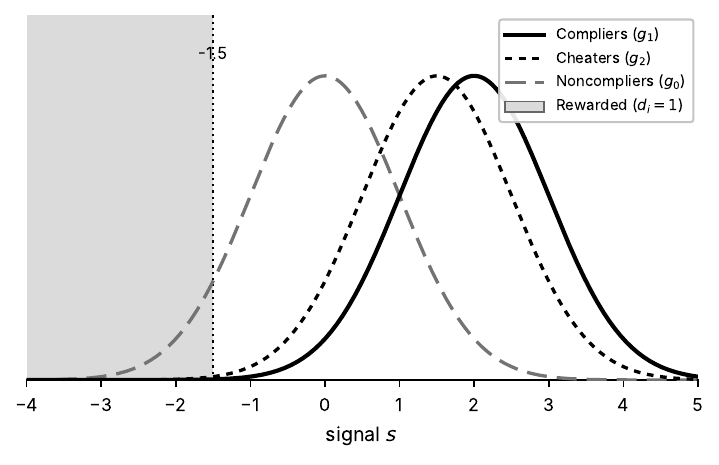} &
\includegraphics[scale=0.55]{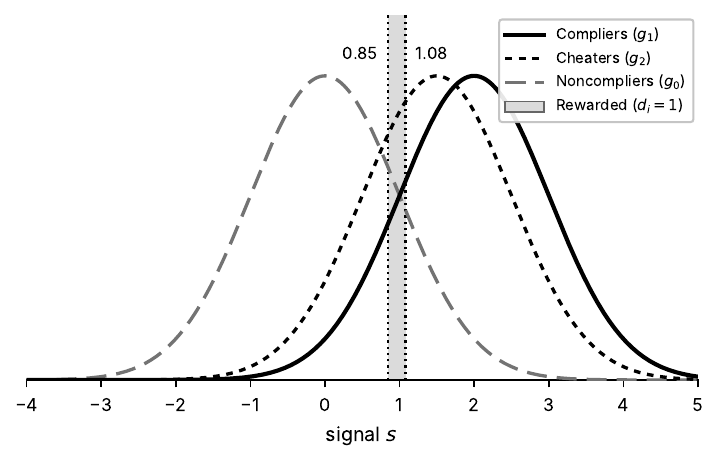}\\
\textbf{Optimal one-cut rule} & \textbf{Better two-cut rule}
\end{tabular}
}
\caption{Comparing Threshold and Inner Two-Cut Rules
\label{Fig:TwoRulesWithCheatingInner}}
\end{figure}

\begin{table}[H]
\centering
\resizebox{\textwidth}{!}{%
\begin{tabular}{|l||c||c|} \hline
& \textbf{Most Accurate Threshold} & \textbf{Inner Two-Cut Rule} \\
& $\tau^*=-1.5$ & $(\tau_L^*,\tau_H^*)=(0.85,1.08)$ \\ \hline\hline
\textbf{Rewarded signals} & $(-\infty,-1.5]$ & $[0.85,1.08]$ \\ \hline
\textbf{Accuracy}   & 87.5\% & 88.1\% \\ \hline
\textbf{Compliance} & 6.3\% & 6.5\% \\ \hline
\textbf{Cheating}   & 0\% & 17.4\% \\ \hline
\textbf{Reward prob.\ $(S_0,S_1,S_2)$} & $(0.067,0.000,0.001)$ & $(0.058,0.054,0.079)$ \\ \hline
\textbf{Prevalence $(\pi_0,\pi_1,\pi_2)$} & $(0.937,0.063,0.000)$ & $(0.761,0.065,0.174)$ \\ \hline
\end{tabular}%
}
\caption{Example~\ref{Ex:InnerTwoCut}: most accurate threshold vs.\ the optimal inner two-cut rule. \label{Tab:InnerTwoGlobalAccuracy}}
\end{table}

The inner two-cut rule rewards a narrow band of intermediate scores, and its advantage over the most accurate threshold is one of \emph{incentives}, not classification. Because $\kappa_1-\kappa_2=0.4$ is small relative to $\kappa_1-\kappa_0=1$, the individual's compliance-versus-cheating incentive, $c(1,2;\delta,r,\kappa)=r\big(S_1(\delta)-S_2(\delta)\big)/(\kappa_1-\kappa_2)$, is particularly sensitive to the rule. In fact, the optimal rule's ``interior band of rewards'' actually induces a greater reward probability for the individual if he or she cheats than if he or she complies ($S_2\approx0.079>S_1\approx0.054$) and, because cheating ($\beta_i=2$) generates a different signal than non-compliance ($\beta_i=0$), this shift in the individual's incentives affects the rule's accuracy. What makes the inner two-cut rule better from the designer's perspective than a left-tailed threshold in this environment is the fact that the best left-tailed rule essentially pools truly compliant and ``cheating'' individuals together,  focusing on screening out ``truly non-compliant individuals,'' as opposed to cheaters: the inner two-cut rule does not completely sidestep this issue (which emanates from the fact that the designer has only two possible classification decisions to assign to the individual), but effectively induces a better balance of true and false positives from the accuracy-maximizing designer's perspective. Along these lines, it is useful to contrast this example with Example~\ref{Ex:OuterTwoCut}.  The most-accurate rule sometimes suppresses cheating (\textit{e.g.}, an outer two-cut rule), but sometimes it can actually promote cheating (\textit{e.g.}, an inner two-cut rule).
\end{example}

\section{Conclusion \label{Sec:Conclusion}}

This paper characterizes globally optimal binary classification when behavior responds endogenously to the rule and the designer has linear preferences over the individual's chosen behavior and the classification assigned to him or her.   Assuming the individual knows the rule chosen by the designer, always prefers being positively classified (\textit{i.e.}, rewarded) by the rule, and chooses his or her behavior with private information about his or her direct behavioral costs, we show that the designer always has at least one optimal rule whose number of cutpoints is strictly less than the number of behaviors that the individual might choose.  

In the two-behavior baseline, some optimal rule is a single threshold (Theorem~\ref{quotaTheorem})---though not necessarily the classical right-tailed
Neyman--Pearson test. A designer may strictly prefer a left-tailed threshold rule that depresses equilibrium compliance to shape the base rate it must classify.  However, when the designer knows the individual's cost of compliance in the two-behavior case, the optimal rule for any compliance-oriented designer must be a right-tailed threshold (Proposition~\ref{prop:obs}). We interpret this result as indicating that the optimality of classifiers that appear ``perverse'' for a moral hazard situation emerges due to the designer's implicit adverse selection problem when the cost of compliance is not known by the designer \textit{ex ante}.  When the individual can also game the signal through some third behavior, the optimal rule can require two cuts (Theorem~\ref{Nbound})---rewarding a middle band of signals or its
complement. More generally, Theorem~\ref{Nbound} tells us that if the individual has $N$ behaviors to choose from, some optimal rule has at most $N-1$ cutpoints.  This implies that the maximum required complexity of an optimal rule is bounded by the behavioral environment that the designer is actually charged with screening.  

\newpage
\bibliographystyle{plainnat}
\bibliography{john-book}

\appendix
\section{Technical Appendix \label{Sec:Appendix}}


\subsection{\label{appProofs} Proofs}

Throughout, the set of classifiers is $\mathcal{D}\equiv\{\delta\in L^\infty(\mathbf{R}):0\leq\delta(s)\leq 1\text{ a.e.}\}$.  Our first lemma is standard and establishes that this set is convex and compact in the weak-$\ast$ topology.

\begin{lemma}
\label{Slemma}
$\mathcal{D}$ is convex and compact in the weak-$\ast$ topology.
\end{lemma}
\begin{proof}
To see that $\mathcal{D}$ is convex, consider any pair of classifiers, $\delta^1,\delta^2\in\mathcal{D}$ and
any number $\lambda\in[0,1]$, and then note that for almost all $s \in \mathbf{R}$, $\lambda\delta^1(s)+(1-\lambda)\delta^2(s)$ must be between 0 and 1, implying that $\lambda\delta^1(s)+(1-\lambda)\delta^2(s) \in \mathcal{D}$.

To show that $\mathcal{D}$ is compact in the weak-$\ast$ topology, note that $L^\infty=(L^1)^*$.  Then, by the Banach--Alaoglu theorem, the closed unit ball is weak-$\ast$
compact, and $\mathcal{D}$ is a weak-$\ast$ closed subset of $L^\infty$, implying that $\mathcal{D}$ is weak-$\ast$ compact as well.
\end{proof}

For the next result, we represent the designer's payoff \eqref{dUtility} and reward probability \eqref{quotaEq}, as functions of the $N$-dimensional vector of success probabilities.  Specifically, we denote the designer's payoff by 
\[
\Omega:[0,1]^{|\mathcal{B}|}\to\mathbf{R},
\] 
and denote the reward probability by 
\[
\Psi:[0,1]^{|\mathcal{B}|}\to\mathbf{R}.
\]
For any classifier $\delta$, we denote the success probabilities associated with $\delta$ by 
\begin{eqnarray*}
S(\delta) & \equiv & (S_\beta(\delta))_{\beta\in\mathcal{B}}, 
\end{eqnarray*}
and, for any $\beta$, we denote the probability the individual chooses $\beta$ under $\delta$ by 
\begin{eqnarray*}
\pi^*_\beta(\delta) & \equiv & \Pr\left[\beta_i^*(c_i; \delta,\mathcal{E}) = \beta\right] \text{ for each } \beta \in \mathcal{B},
\end{eqnarray*}
and, finally, we denote the $N$-dimensional vector of these probabilities under $\delta$ by 
\begin{eqnarray*}
\pi^*(\delta) & \equiv & (\pi^*_\beta(\delta))_{\beta\in\mathcal{B}}.
\end{eqnarray*}

\begin{lemma}
\label{Sreduction}
Fix an environment $\mathcal{E}$. Then
\begin{enumerate}
\item $U_D=\Omega\circ S$ and $v=\Psi\circ S$;
\item $\mathcal{P}\equiv S(\mathcal{D})\subset\mathbf{R}^{|\mathcal{B}|}$ is compact and convex (the ROC region when $\mathcal{B}=\{0,1\}$);
\item $\pi^*$ is continuous on $S$, depending only on the differences $S_\beta-S_{\beta'}$; and
\item $\Omega$ and $\Psi$ are continuous.
\end{enumerate}
\end{lemma}

\begin{proof} The proof proceeds in the order of the lemma's conclusions. \\~\\
The first conclusion ($U_D=\Omega\circ S$ and $v=\Psi\circ S$) follows by definition. \\~\\
The second conclusion ($\mathcal{P}$ is a convex, compact image of $\mathcal{D}$) follows because the assumption that $g_\beta\in L^1$ implies that $S$ is linear and weak-$\ast$ continuous and, by Lemma~\ref{Slemma}, $\mathcal{D}$ is convex and compact in the weak-$\ast$ topology.\\~\\
The third conclusion (continuity of $\pi^*$ and its dependence on $S$ only through the differences $S_\beta-S_{\beta'}$) follows from \eqref{behavioralGeneral}: each indifference cost \eqref{Eq:IndiffCost} depends on $S$ only through the difference $S_\beta-S_{\beta'}$, so $\underline{c}_\beta$ and $\overline{c}_\beta$ do as well; hence $\pi^*_\beta=\max\{0,F(\overline{c}_\beta)-F(\underline{c}_\beta)\}$ depends only on those differences and, $F$ being continuous, is continuous in $S$. \\~\\
For the fourth conclusion (continuity of $\Omega$ \& $\Psi$), note that  
\[
\Omega(S)=\sum_\beta\pi^*_\beta(S)\big(S_\beta A_\beta^1+(1-S_\beta)A_\beta^0\big)
\]
and
\[
\Psi(S)=\sum_\beta\pi^*_\beta(S)\,S_\beta
\]
are each finite sums of products of $\pi^*_\beta$ with polynomials in $S$ and, by the third conclusion, $\pi^*_\beta$ is continuous, implying that $\Omega$ and $\Psi$ are continuous functions of $S$.
\end{proof}

\noindent \textbf{Remark.} \textit{Because $\Omega$ is continuous and $\{S\in\mathcal{P}:\Psi(S)\leq q\}$ is compact and nonempty, $\Omega$ attains a maximum over it; since $U_D=\Omega\circ S$, any rule $\delta^*$ whose profile $S(\delta^*)$ attains that maximum is optimal for the designer.}\\~\\
The orientation in Theorem~\ref{quotaTheorem} depends on the sign of the complier coefficient in $W$, so we need that coefficient in explicit form. When the reduced objective and constraint are differentiable at $S^*$---as in the baseline, where $\pi^*=F(r(S_1-S_0))$ is smooth---it is an ordinary gradient.

\begin{lemma}
\label{SmoothFOC}
Suppose $\delta^*$ is optimal in the unconstrained problem and $\Omega$ is differentiable at $S^*\equiv S(\delta^*)$. Then
\[
W(s ; \delta^*)=\sum_\beta C_\beta \cdot g_\beta(s), 
\]
where $C=\nabla\Omega(S^*)$, and $\delta^*$ satisfies the following:
\[
\delta^*(s)= \begin{cases}
1 & \text{ a.e.\ where } W(s; \delta^*)>0, \text{ and}\\
0 & \text{ a.e.\ where } W(s; \delta^*)<0.
\end{cases}
\]
\end{lemma}
\begin{proof}
By Lemma~\ref{Sreduction}, $U_D=\Omega\circ S$ and $\mathcal{P}=S(\mathcal{D})$ is convex, so $S^*$ maximizes $\Omega$ over $\mathcal{P}$. 

For any classifier $\delta\in\mathcal{D}$, there exists $\hat{t}>0$ such that, for all $t \in (0,\hat{t})$,  $\delta_t=(1-t) \cdot \delta^*+t \cdot \delta \in \mathcal{D}$.  Then, by the linearity of $S$, it follows that $S(\delta_t)=(1-t)S^*+t\,S(\delta)$.  The optimality of $S^*$ implies that $\Omega(S(\delta_t))\le\Omega(S^*)$.  Finally, differentiating $\Omega$ at $t=0^+$ yields:
\[
\langle\nabla\Omega(S^*),\,S(\delta)-S^*\rangle\le0\qquad\text{for every }\delta\in\mathcal{D}.
\]

Since $C=\nabla\Omega(S^*)$, the left-hand side equals $\int W\,(\delta-\delta^*)\,ds$. Hence $\delta^*$ maximizes the linear functional $\int W\delta\,ds$ over $\mathcal{D}$, which is maximized pointwise; so $\delta^*=1$ a.e.\ where $W>0$ and $\delta^*=0$ a.e.\ where $W<0$.
\end{proof}


\paragraph{Slices.} Fix a vector of \textbf{gaps} $e=(e_\beta)_{\beta\in\mathcal{B}\setminus\{0\}}$, normalized with respect to $\beta=0$.\footnote{There are $N-1$ such gaps, one for each behavior other than noncompliance.} The \textbf{slice} of $\mathcal{P}=S(\mathcal{D})$ consistent with $e$ is
\[
\mathcal{L}(e)\equiv\{S\in\mathcal{P}:\ S_\beta-S_0=e_\beta\ \text{for all }\beta\in\mathcal{B}\setminus\{0\}\}.
\]
Setting $t=S_0$ and $e_0=0$, every profile in the slice has $S_\beta=t+e_\beta$.

\begin{lemma}
\label{lem:slice}
Fix a gap vector $e$ for which $\mathcal{L}(e)$ is nonempty. Then:
\begin{enumerate}
\item $\mathcal{L}(e)$ is a closed and bounded line segment: $t \equiv S_0$ ranges over $[\underline t(e),\overline t(e)]$.
\item The prevalences, $\{\pi_\beta(e)\}_{\beta \in \mathcal{B}}$, are constant on $\mathcal{L}(e)$.
\item The designer's payoff is affine in $t$: 
\[
U_D=\mathrm{const}(e)+\Lambda(e)\cdot t, 
\]
where $\Lambda(e) \equiv \sum_{\beta\in\mathcal{B}}\pi_\beta(e)\big(A_\beta^1-A_\beta^0\big)$.
\item The reward rate is affine in $t$: $v=t+c(e)$ where  $c(e)=\sum_{\beta}\pi_\beta(e) \cdot e_\beta$.
\end{enumerate}
\end{lemma}
\begin{proof}
We prove each of the four conclusions in order.
\begin{enumerate}
\item Fixing the gap vector $e$ fixes each difference $S_\beta-S_0=e_\beta$---a system of $N-1$ independent linear equations whose solution set is the line
\[
\ell(e)=\{\,e+t\mathbf{1}:\ t\in\mathbf{R}\,\},\qquad \mathbf{1}=(1,\dots,1)\in\mathbf{R}^N,
\]
through $e$ in the direction $\mathbf{1}$ (every coordinate moves with $t=S_0$). Thus $\mathcal{L}(e)=\mathcal{P}\cap\ell(e)$, and because $\mathcal{P}$ is compact and convex (Lemma~\ref{Sreduction}) this intersection is a closed, bounded segment; the coordinate $t=S_0$ ranges over the interval $[\underline t(e),\overline t(e)]$, where
\[
\underline t(e)=\min\{t:e+t\mathbf{1}\in\mathcal{P}\}
\qquad\text{and}\qquad
\overline t(e)=\max\{t:e+t\mathbf{1}\in\mathcal{P}\}.
\]
\item Note that, by Lemma~\ref{Sreduction}, the prevalences ($\{\pi_\beta(e)\}_{\beta \in \mathcal{B}}$) depend only upon $\{S_\beta-S_0\}_{\beta \in \mathcal{B}}$.  Because $\mathcal{L}(e)$ is identified by holding $\{S_\beta-S_0\}_{\beta \in \mathcal{B}}$ fixed, it follows that $\pi_\beta(e)$ is constant on $\mathcal{L}(e)$.
\item With the prevalences fixed, $U_D=\sum_\beta\pi_\beta(e)\big(S_\beta A_\beta^1+(1-S_\beta)A_\beta^0\big)$; substituting $S_\beta=t+e_\beta$ and collecting the $t$-free terms gives
\[
U_D=\mathrm{const}(e)+\Big(\sum_\beta\pi_\beta(e)\big(A_\beta^1-A_\beta^0\big)\Big)t=\mathrm{const}(e)+\Lambda(e)\,t.
\]
\item Because $\sum_\beta\pi_\beta(e)=1$ and $e_0=0$,
\[
v=\sum_\beta\pi_\beta(e)\,S_\beta=\sum_\beta\pi_\beta(e)\,(t+e_\beta)=t+\sum_\beta\pi_\beta(e)\,e_\beta=t+c(e).
\]
\end{enumerate}
\end{proof}
\begin{lemma}
\label{lem:endpoint}
For every environment $\mathcal E$ and gap vector $e$, each endpoint of the segment $\mathcal{L}(e)$---the profile at $t=\overline t(e)$ or at $t=\underline t(e)$---is attained by a rule with at most $N-1$ cuts.
\end{lemma}
\begin{proof}
Take the upper endpoint, $t=\overline t(e)$.\footnote{The lower endpoint can be handled in an identical fashion, replacing $\max$ in \eqref{eq:lp} with $\min$ (equivalently $\nu\le 0$ below).}  Because $t=S_0=\int g_0(s) \cdot \delta(s) ds$, a rule attains $t$ when it solves:
\begin{equation}\label{eq:lp}
\max_{\delta\in\mathcal{D}}\ \int g_{0}\,\delta
\quad\text{subject to}\quad
\int\big(g_{\beta}-g_{0}\big)\delta=e_\beta,\ \ \beta\in\mathcal{B}\setminus\{0\}.
\end{equation}
Note that \eqref{eq:lp} is a linear programming problem over $\mathcal{D}$, which is convex and
weak-$\ast$ compact, by Lemma~\ref{Slemma}.\footnote{The problem's objective, $\delta\mapsto\int g_0\,\delta$,
and the $N-1$ constraints, $\delta\mapsto\int(g_\beta-g_0)\,\delta$, are each linear and weak-$\ast$ continuous.} Accordingly, let $\Phi:\mathcal{D}\to\mathbf{R}^{N}$ map each classifier $\delta \in \mathcal{D}$ into (1) the evaluation of its $N-1$ constraints and (2) the evaluation of the objective as follows:
\[
\Phi(\delta)=\big(\int (g_1-g_0) \delta, \ldots, \int (g_{N-1}-g_0) \delta, \int g_0\,\delta\big), 
\]
and note that the image of $\mathcal{D}$ under $\Phi$, $I\equiv\Phi(\mathcal{D})$, is convex and compact. If a classifier $\delta^\circ \in \mathcal{D}$ solves~\eqref{eq:lp}, then the final coordinate (the objective valuation) of $\Phi(\delta^\circ)$ is at least as large as those of all elements of $I$ whose first $N-1$ coordinates equal the incentive gaps, $e$: $\Phi(\delta^\circ)$ lies on the boundary of the set $I$.  Therefore, by the supporting hyperplane theorem, we can conclude that there must exist coefficients $(\mu_\beta)_{\beta\neq0}$ and $\nu\ge0$, not all zero, such that $\delta^\circ$ maximizes $\int W\,\delta$ over $\mathcal{D}$, where
\begin{equation}\label{eq:endpointW}
W=\nu\,g_{0}+\sum_{\beta\in\mathcal{B}\setminus\{0\}}\mu_\beta\big(g_{\beta}-g_{0}\big).
\end{equation}
Because $\int W\,\delta$ is linear in $\delta$, it can be maximized in a point-wise fashion, which implies that (1) $\delta^\circ(s)=1$ for almost every signal $s$ with $W(s)>0$ and (2) $\delta^\circ(s)=0$ for almost every signal $s$ with $W(s)<0$, which implies that $\delta^\circ$ switches value only at the zeros of $W$.

\textsc{$W\not\equiv0$.} Collecting \eqref{eq:endpointW} as $W=\sum_\beta C_\beta g_\beta$ gives $C_\beta=\mu_\beta$ for $\beta\neq0$ and $C_0=\nu-\sum_{\beta\neq0}\mu_\beta$, so $\sum_\beta C_\beta=\nu$. If $\nu>0$, the coefficients do not all vanish. If $\nu=0$, then $(\mu,\nu)\neq0$ forces $\mu\neq0$, so some $C_\beta=\mu_\beta\neq0$. Either way $C\neq0$, and since Assumption~\ref{NbehaviorAss} makes the $N$ densities linearly independent, $W\not\equiv0$.

\textsc{Counting cuts.} $W$ is a nontrivial combination of the $N$ densities, so by Assumption~\ref{NbehaviorAss} it has at most $N-1$ zeros, and $\delta^\circ$ has at most $N-1$ cuts.
\end{proof}

\medskip

We now prove the first main result, Theorem~\ref{quotaTheorem}.  As mentioned in the body of the article, Theorem~\ref{quotaTheorem} is actually a corollary of our most general result, Theorem~\ref{Nbound}, but we first prove Theorem~\ref{quotaTheorem} directly, for pedagogical and illustrative purposes.

\medskip
\noindent\textbf{Theorem~\ref{quotaTheorem}.}
\textit{For every environment $\mathcal{E}$, $O(\mathcal{E})\cap\mathcal{T}\neq\emptyset$. Furthermore, there exists a nonempty open set of environments $\mathscr{E}^{L}\subset\mathscr{E}$ such that $\mathcal{E}\in\mathscr{E}^{L}\Rightarrow O(\mathcal{E})\cap\mathcal{T}^R=\emptyset$.}

\begin{proof}
To show that some threshold rule is optimal, note that $\mathcal{B}=\{0,1\}$ means $N=2$, so $\mathcal{T}^{N-1}=\mathcal{T}$.  Accordingly, Theorem~\ref{Nbound} implies that there exists an optimal threshold rule: $O(\mathcal{E})\cap\mathcal{T}\neq\emptyset$.

Turning to the orientation of an optimal threshold rule, write the designer's reduced objective as a function of the profile $S=(S_0,S_1)$:
\[
\Omega(S)=\pi_1^*\big[S_1 A_1^1+(1-S_1)A_1^0\big]+(1-\pi_1^*)\big[S_0 A_0^1+(1-S_0)A_0^0\big],\qquad \pi_1^*=F\big(r(S_1-S_0)\big).
\]
Because $F$ is smooth, $\Omega$ is differentiable, so Lemma~\ref{SmoothFOC} applies: an optimal $\delta^*$ is bang-bang in
\[
W(s; \delta^*) = \tilde{X}(\delta^*)\cdot g_1(s)+\tilde{Y}(\delta^*)\cdot g_0(s),
\qquad\big(\tilde{X}(\delta^*),\tilde{Y}(\delta^*)\big)=\nabla\Omega(S^*),
\]
where $S^*=S(\delta^*)$.  Writing
\[
\rho\equiv\frac{\partial\pi_1^*}{\partial S_1}=-\frac{\partial\pi_1^*}{\partial S_0}=r\,f\big(r(S_1-S_0)\big)\ge0
\qquad\text{and}\qquad
\Xi\equiv\frac{\partial U_D}{\partial\pi_1^*}
\]
(the designer's marginal value of raising the compliance rate), differentiating $\Omega$ and evaluating at $S^*$ yields:
\begin{eqnarray*}
\tilde{X}(\delta^*) & = & \frac{\partial\Omega}{\partial S_1}(S^*) \;=\; \underbrace{\pi_1^*(A_1^1-A_1^0)}_{\text{interim}} \;+\; \underbrace{\rho\,\Xi}_{\text{base rate}}\,,\\[4pt]
\tilde{Y}(\delta^*) & = & \frac{\partial\Omega}{\partial S_0}(S^*) \;=\; \underbrace{(1-\pi_1^*)(A_0^1-A_0^0)}_{\text{interim}} \;-\; \underbrace{\rho\,\Xi}_{\text{base rate}},
\end{eqnarray*}
where $\pi_1^*$, $\rho$, and $\Xi$ are evaluated at $S^*$.
Accordingly, dividing $W$ by $g_0>0$, it follows that 
\[
\operatorname{sign} \bigg( W(s; \delta^*) \bigg) = \operatorname{sign}\!\left(\tilde{X} \cdot \frac{g_1(s)}{g_0(s)} + \tilde{Y}\right), 
\]  
By Assumption \ref{NbehaviorAss} and our orientation normalization, the likelihood ratio ($g_1(s)/g_0(s)$) is strictly increasing in $s$.  This implies that $W(\tilde{s}; \delta^*)=0$ at at most one value $\tilde{s}$.  Accordingly, $\delta^*$ is right-tailed if $\tilde{X}>0$, and $\delta^*$ is left-tailed if $\tilde{X}<0$. If $\tilde{X}=0$, then $W(s; \delta^*)= \tilde{Y} \cdot g_0(s)$, implying that $\delta^*$ is constant with respect to $s$.  Accordingly, $\delta^*(s)=0$ for all $s \in \mathbf{R}$ if $\tilde{Y}<0$, and $\delta^*(s)=1$ for all $s \in \mathbf{R}$ if $\tilde{Y}>0$.  Finally, if $\tilde{X}=\tilde{Y}=0$, then
$W(s ; \delta^*)=0$ for all $s \in \mathbf{R}$, so the first-order sign condition does not restrict $\delta^*$ and its orientation is indeterminate; the existence of an optimal threshold is nonetheless guaranteed, since $O(\mathcal{E})\cap\mathcal{T}\neq\emptyset$ was already established above from Theorem~\ref{Nbound}, whose proof establishes the existence of a threshold optimum without appealing to the sign of the marginal value.

Finally, to see that there is a nonempty open set of environments in which no right-tailed threshold rule is optimal, note that Example~\ref{Ex:LeftTailedOptimalAccuracy} numerically establishes an environment in which an interior left-tailed threshold rule strictly dominates every right-tailed threshold rule.  The maximal payoff achievable by each of the two orientations is continuous in $\mathcal{E}$, implying that the strict inequality persists on an open neighborhood $\mathscr{E}^{L}$, on which $O(\mathcal{E})\cap\mathcal{T}^R=\emptyset$, as was to be shown.
\end{proof}

\medskip

We now prove Theorem~\ref{Nbound}.

\medskip
\noindent\textbf{Theorem~\ref{Nbound}.}\ \textit{For every environment $\mathcal{E}$ with $N$ behaviors ($\mathcal{B}=\{0,1,\ldots,N-1\}$), $O(\mathcal{E})\cap\mathcal{T}^{N-1}\neq\emptyset$.}
\begin{proof}
An optimum $\delta^*$ exists by Lemma~\ref{Sreduction}; let $e^*$ be its gap vector, so its profile lies in $\mathcal{L}(e^*)$. By the third conclusion of Lemma~\ref{lem:slice}, $U_D$ on $\mathcal{L}(e^*)$ equals $\mathrm{const}+\Lambda(e^*)t$, an affine function on a closed bounded interval, maximized at $\overline t(e^*)$ if $\Lambda(e^*)>0$, at $\underline t(e^*)$ if $\Lambda(e^*)<0$, and at either if $\Lambda(e^*)=0$. In every case that endpoint's value is at least $U_D(\delta^*)$, so the endpoint profile is also optimal; by Lemma~\ref{lem:endpoint} it is attained by a rule with at most $N-1$ cuts.  Then, the first conclusion of Lemma~\ref{Sreduction} implies that $\delta^*$ is optimal, as was to be shown.
\end{proof}

\medskip

\subsubsection{The Quota with Two Behaviors ($\mathcal{B}=\{0,1\}$)} 

With two behaviors and no quota some optimal rule is a single threshold (Theorem~\ref{quotaTheorem}); a binding quota raises this bound by at most one cut. The reason is the fourth conclusion of Lemma~\ref{lem:slice}: the quota is a ceiling $t\le q-c(e)$ on each slice, which can move the optimum from a slice endpoint (at most one cut, by Lemma~\ref{lem:endpoint}) to an interior point of the slice, which costs one additional cut (Lemma~\ref{lem:interior}).

\begin{lemma}\label{lem:interior}
Let $\mathcal{B}=\{0,1\}$. Then every profile in $\mathcal{P}$---including those interior to their slice---is attained by a rule with at most two cuts.
\end{lemma}
\begin{proof}
Fix $FP\in(0,1)$ and consider the rules that reward exactly one interval with $g_0$-mass $FP$, indexed by the left endpoint $a$ with right endpoint $b(a)=G_0^{-1}(G_0(a)+FP)$. The induced $TP(a)=G_1(b(a))-G_1(a)$ is continuous in $a$, and at the two ends of the parameter range the interval degenerates to a one-cut (threshold) rule; under the MLRP these attain, respectively, the smallest and the largest $TP$ consistent with that $FP$. By the intermediate value theorem every intermediate $TP$ is attained by some such interval, a rule with at most two cuts. Hence every achievable $(FP,TP)$ is reached by a rule with at most two cuts.
\end{proof}

\medskip

\noindent\textbf{Proposition~\ref{Pr:BinaryQuota}.}\ \textit{There exist a quota $q\in(0,1)$ and a nonempty open set of two-behavior environments $\mathscr{E}^q\subset\mathscr{E}$ such that, for each $\mathcal{E}\in\mathscr{E}^q$, $O_q(\mathcal{E})\cap\mathcal{T}=\emptyset$ and $O_q(\mathcal{E})\cap\mathcal{T}^2\neq\emptyset$.}
\begin{proof}
Suppose that $\mathcal{B}=\{0,1\}$ (so $N=2$) and fix a quota $q\in(0,1)$ to be chosen. For an environment $\mathcal{E}$, write
\begin{eqnarray*}
V_{\mathcal{T}}(\mathcal{E}) & \equiv & \max_{\delta\in\mathcal{T}:\,v(\delta)\le q}U_D(\delta),
\qquad\text{and}\\
V_{\mathcal{T}^2}(\mathcal{E}) & \equiv & \max_{\delta\in\mathcal{T}^2:\,v(\delta)\le q}U_D(\delta),
\end{eqnarray*}
for the largest quota-feasible payoffs attainable with a threshold and with a two-cut rule, respectively. (Because (1) $\mathcal{T}$ and $\mathcal{T}^2$ are each compact, (2) $U_D$ and $v$ are continuous (Lemma~\ref{Sreduction}), and (3) the null rule $\delta\equiv0$ has $v=0\le q$, each feasible set is nonempty, and hence each maximum is attained.)

We first demonstrate that some two-cut rule is optimal, with associated value $V_{\mathcal{T}^2}(\mathcal{E})$. Fix any classifier $\delta^*\in O_q(\mathcal{E})$ (an optimum exists by the Remark following Lemma~\ref{Sreduction}), and denote the gaps of $\delta^*$ by $e^*$. The profile of $\delta^*$ is an element of $\mathcal{L}(e^*)$ and, furthermore, this profile is optimal among the quota-feasible profiles in $\mathcal{L}(e^*)$.

Parametrizing $\mathcal{L}(e^*)$ by $t=S_0$, it follows from Lemma~\ref{lem:slice} that $U_D$ is affine in $t$ on $\mathcal{L}(e^*)$ and that the quota $v\le q$ holds exactly when $t\le q-c(e^*)$. Accordingly, the quota-feasible part of $\mathcal{L}(e^*)$ is the interval $[\underline t(e^*),\,\min\{\overline t(e^*),\,q-c(e^*)\}]$, and, being affine, $U_D$ is maximized on this interval at one of its endpoints. If the maximizing endpoint is a slice endpoint ($t=\underline t(e^*)$ or $t=\overline t(e^*)$), then Lemma~\ref{lem:endpoint} attains it with a rule containing no more than one cut; if instead it is the interior ceiling $t=q-c(e^*)<\overline t(e^*)$, then Lemma~\ref{lem:interior} attains it with a rule containing no more than two cuts. In either case the attaining rule shares the profile of $\delta^*$ and is therefore quota-feasible and optimal. Hence $O_q(\mathcal{E})\cap\mathcal{T}^2\neq\emptyset$, and the designer's payoff from an optimal rule equals $V_{\mathcal{T}^2}(\mathcal{E})$.

By the foregoing, a constant or single-cut rule is optimal if and only if $V_{\mathcal{T}}(\mathcal{E})=V_{\mathcal{T}^2}(\mathcal{E})$; equivalently, $O_q(\mathcal{E})\cap\mathcal{T}=\emptyset$ if and only if $V_{\mathcal{T}}(\mathcal{E})<V_{\mathcal{T}^2}(\mathcal{E})$. We establish that this strict gap holds on a nonempty open set of environments by combining two facts. First, $V_{\mathcal{T}}$ is \emph{upper} semicontinuous in $\mathcal{E}$: the correspondence $\mathcal{E}\mapsto\{\delta\in\mathcal{T}:v(\delta)\le q\}$ is nonempty- and compact-valued (it contains $\delta\equiv0$ and is a closed subset of the compact set $\mathcal{T}$) and upper hemicontinuous, because $v$ is jointly continuous (Lemma~\ref{Sreduction}); with $U_D$ continuous, the maximized value is therefore upper semicontinuous.\footnote{Lower hemicontinuity of this correspondence can fail, because a small perturbation of $\mathcal{E}$ can eliminate the thresholds that exhaust the quota; the maximum theorem therefore does not apply and $V_{\mathcal{T}}$ need not be continuous. Upper semicontinuity is all we use.} Second, any \emph{strictly} quota-feasible two-cut rule furnishes a continuous lower bound on $V_{\mathcal{T}^2}$: if $\delta^\circ\in\mathcal{T}^2$ satisfies $v(\delta^\circ;\mathcal{E}_0)<q$, then $v(\delta^\circ;\cdot)<q$ on a neighborhood of $\mathcal{E}_0$ by continuity of $v$, so $V_{\mathcal{T}^2}(\mathcal{E})\ge U_D(\delta^\circ;\mathcal{E})$ there, with the right-hand side continuous in $\mathcal{E}$. Consequently, at any environment $\mathcal{E}_0$ that admits a strictly quota-feasible two-cut rule $\delta^\circ$ with $U_D(\delta^\circ;\mathcal{E}_0)>V_{\mathcal{T}}(\mathcal{E}_0)$, the strict inequality $V_{\mathcal{T}}<V_{\mathcal{T}^2}$ persists on a neighborhood of $\mathcal{E}_0$.

It therefore suffices to exhibit one environment admitting such a rule. Suppose that $g_0=\mathrm{Normal}(0,1)$ and $g_1=\mathrm{Normal}(\mu,1)$,\footnote{Recall that two Normal distributions with common variance and different means form a Chebyshev system, which is equivalent to strict MLRP when $\mathcal{B}$ contains two behaviors.} $c_i\sim\mathrm{Normal}(m_c,\sigma_c)$, and that the designer's payoff $u_D$ is accuracy-aligned, $(A_1^1,A_1^0,A_0^1,A_0^0)=(A,0,1,1)$ with $A>0$; by Lemma~\ref{lem:slice}, $\Lambda(e)=A\,\pi_1(e)>0$ on every slice, so the designer prefers the largest quota-feasible $t$. For an explicit quota $q\in(0,1)$ and parameter vector $(\mu,A,r,m_c,\sigma_c)$,\footnote{For example, consider the following binary behavioral environment: $g_0=\mathrm{Normal}(0,1)$, $g_1=\mathrm{Normal}(2.5,1)$ (\textit{i.e.}, $\mu=2.5$), $r=4$, $A=2$, $c_i \sim \mathrm{Normal}(1.5,0.5)$, and $q=\tfrac12$. The inner two-cut rule $\delta^\circ=\mathbf 1\left[0.57< s < 2.94\right]$ satisfies the quota and induces a reward rate of $v(\delta^\circ)\approx0.446<q$, yielding the designer an expected payoff equal to $U_D(\delta^\circ)\approx1.130$, whereas the best quota-feasible rule with fewer than 2 cuts is a right-tailed threshold with $\tau\approx 2.37$, which yields the designer an expected payoff equal to $V_{\mathcal{T}}(\mathcal{E}_q)\approx1.090$.} the single rewarded interval $\delta^\circ=\mathbf{1}_{[a,b]}\in\mathcal{T}^2$ satisfies both $v(\delta^\circ)<q$ (strict quota slack) and $U_D(\delta^\circ)>V_{\mathcal{T}}(\mathcal{E}_q)$. Hence $V_{\mathcal{T}^2}(\mathcal{E}_q)\ge U_D(\delta^\circ)>V_{\mathcal{T}}(\mathcal{E}_q)$, and by Step 2 the strict gap holds on a neighborhood $\mathscr{E}^q\subset\mathscr{E}$, on which $O_q(\mathcal{E}')\cap\mathcal{T}=\emptyset$ and $O_q(\mathcal{E}')\cap\mathcal{T}^2\neq\emptyset$, as was to be shown.
\end{proof}

\medskip

\noindent\textbf{Proposition~\ref{prop:obs}.}\ \textit{Suppose that $c_i=\hat{c}\in\mathbf{R}$ with probability~1. Then a rule is globally optimal for a compliance-oriented designer only if it is a right-tailed threshold rule.}
\begin{proof}
Because $c_i=\hat{c}$ with probability~1, the designer perfectly anticipates
the individual's response to any rule $\delta \in \mathcal{D}$:
\begin{eqnarray*}
\beta_i^*(\delta; \hat{c}) & = & \begin{cases}
0 & \text{ if } \hat{c} >  r\Delta_\delta, \\
1 & \text{ if } \hat{c}\le r\Delta_\delta,
\end{cases}
\end{eqnarray*}
where $\Delta_\delta=TP(\delta)-FP(\delta)$
and the individual complies when indifferent.\footnote{Breaking the
individual's indifference the other way makes the set of compliance-inducing
rules open, so the designer's problem \emph{can} fail to have a maximizer when
the optimal payoff is approached only along the indifference boundary;
resolving ties in favor of compliance avoids this.} This partitions $\mathcal{D}$ into the rules that induce compliance and
those that do not,
\[
\mathcal{D}^1=\left\{\delta\in\mathcal{D}:\hat{c}\le r\Delta_\delta\right\},
\qquad
\mathcal{D}^0=\left\{\delta\in\mathcal{D}:\hat{c}> r\Delta_\delta\right\},
\]
and the designer's payoff is $A_1^0+(A_1^1-A_1^0)\,TP(\delta)$ on $\mathcal{D}^1$ and
$A_0^0-(A_0^0-A_0^1)\,FP(\delta)$ on $\mathcal{D}^0$.

On $\mathcal{D}^1$ the payoff is strictly increasing in $TP(\delta)$ (because
$A_1^1>A_1^0$), so any optimal rule in $\mathcal{D}^1$ maximizes $TP(\delta)$
subject to $\Delta_\delta\ge\hat{c}/r$. Its maximizer lies on the upper
boundary of the ROC region
$\{(FP(\delta),TP(\delta)):\delta\in\mathcal{D}\}$, which under Assumption~\ref{NbehaviorAss} and our orientation normalization is
traced only by right-tailed threshold rules (up to sets of measure zero)
\citep{KarlinRubin56}. Denote the resulting value $V^1$.

On $\mathcal{D}^0$ the payoff is strictly decreasing in $FP(\delta)$ (because
$A_0^0>A_0^1$), so any optimal rule minimizes $FP(\delta)$. If $\hat{c}>0$, the
null rule $\delta\equiv 0=\delta^+_{+\infty}\in\mathcal{D}^0$ attains
$FP(\delta)=0$ and is the unique minimizer---a (degenerate) right-tailed
threshold---with value $V^0=A_0^0$. If instead $\hat{c}\le 0$, every
$\delta\in\mathcal{D}^0$ has $\Delta_\delta<\hat{c}/r\le 0$, so
$FP(\delta)>TP(\delta)\ge 0$ and its payoff is strictly below $A_0^0\le A_1^1$;
because $\delta\equiv 1\in\mathcal{D}^1$ attains payoff $A_1^1$, no rule in
$\mathcal{D}^0$ is globally optimal.

Any globally optimal rule attains $\max\{V^1,V^0\}$ and hence solves one of
the two cell problems, whose maximizers are---up to measure zero---right-tailed
thresholds. Hence every globally optimal rule is a right-tailed threshold.
\end{proof}

\end{document}